\IfFileExists{venue_preamble.tex}{\def\VenueMode{1}
  \input{venue_preamble}
}{\documentclass[11pt]{article}
  \usepackage[margin=1in]{geometry}
}

\usepackage{enumitem}
\usepackage{tikz}
\usetikzlibrary{arrows.meta,calc}
\usepackage[T1]{fontenc}
\usepackage{microtype}
\usepackage{amsmath}
\usepackage{amssymb}
\usepackage{amsthm}
\usepackage{aliascnt}
\usepackage{mathtools}
\usepackage{graphicx}
\usepackage{booktabs}
\usepackage{xcolor}
\definecolor{linkblue}{HTML}{004488}
\definecolor{tolblue}{HTML}{4477AA}
\definecolor{tolred}{HTML}{EE6677}
\definecolor{tolgreen}{HTML}{228833}
\definecolor{tolyellow}{HTML}{CCBB44}
\definecolor{tolcyan}{HTML}{66CCEE}
\definecolor{tolpurple}{HTML}{AA3377}
\definecolor{tolgrey}{HTML}{BBBBBB}
\colorlet{tolbluetint}{tolblue!18}
\colorlet{tolredtint}{tolred!18}
\usepackage{hyperref}
\usepackage[nameinlink,capitalize,noabbrev]{cleveref}

\ifdefined\VenueMode
\else
  \hypersetup{
    colorlinks=true,
    citecolor=linkblue,
    linkcolor=linkblue,
    urlcolor=linkblue
  }
\fi

\graphicspath{{figures/}}
\allowdisplaybreaks

\newcommand{\R}{\mathbb{R}}

\newcommand{\E}{\mathbb{E}}

\DeclareMathOperator{\rank}{rank}

\theoremstyle{plain}
\newtheorem{theorem}{Theorem}[section]
\newaliascnt{lemma}{theorem}
\newtheorem{lemma}[lemma]{Lemma}
\aliascntresetthe{lemma}
\newaliascnt{proposition}{theorem}
\newtheorem{proposition}[proposition]{Proposition}
\aliascntresetthe{proposition}
\newaliascnt{corollary}{theorem}
\newtheorem{corollary}[corollary]{Corollary}
\aliascntresetthe{corollary}
\newaliascnt{conjecture}{theorem}

\aliascntresetthe{conjecture}

\theoremstyle{definition}
\newaliascnt{definition}{theorem}
\newtheorem{definition}[definition]{Definition}
\aliascntresetthe{definition}
\newaliascnt{assumption}{theorem}

\aliascntresetthe{assumption}
\newaliascnt{example}{theorem}

\aliascntresetthe{example}

\theoremstyle{remark}
\newaliascnt{remark}{theorem}

\aliascntresetthe{remark}

\newcommand{\eps}{\varepsilon}

\newcommand{\A}{\mathcal A}

\newcommand{\G}{\Gamma}
\newcommand{\diam}{\operatorname{diam}}
\newcommand{\dist}{\operatorname{dist}}
\newcommand{\sgn}{\operatorname{sgn}}
\newcommand{\inter}{\operatorname{int}}
\newcommand{\pa}{\mathsf{A}}

\definecolor{ink}{HTML}{24374A}
\newcommand{\sm}{\lesssim}
\newcommand{\gm}{\gtrsim}
\newcommand{\smc}{\lesssim_c}
\newcommand{\gmc}{\gtrsim_c}
\newcommand{\pb}{\mathsf{B}}

\newcommand{\PaperTitle}{An \texorpdfstring{$O(nk^{3/2-\eps})$}{O(nk\string^(3/2−ε))} Bound for \texorpdfstring{$k$}{k}-Sets in Three Dimensions}
\newcommand{\AuthorCao}{Yang Cao}
\newcommand{\AuthorQi}{Haoran Qi}
\newcommand{\AuthorWang}{Hanzhi Wang}
\newcommand{\PaperAuthors}{\AuthorCao\thanks{Pennsylvania State University. \texttt{yangcao@psu.edu}.} \and \AuthorQi\thanks{Jilin University.} \and \AuthorWang\thanks{Tsinghua University.}}
\newcommand{\PaperPdfAuthors}{\AuthorCao, \AuthorQi, \AuthorWang}
\newcommand{\PaperDate}{}

\newif\ifPaperPrintReferences
\PaperPrintReferencestrue

\title{\PaperTitle}
\author{\PaperAuthors}
\date{\PaperDate}
\hypersetup{pdftitle={\PaperTitle},pdfauthor={\PaperPdfAuthors}}

\providecommand{\PaperMakeTitle}{\maketitle}
\providecommand{\PaperPrintBibliography}{\ifPaperPrintReferences
    \bibliographystyle{alpha}
    \bibliography{references}
  \fi}
\providecommand{\PaperEndMatter}{}

\begin{document}

\PaperMakeTitle

\begin{abstract}
A $k$-set of a finite set $P\subset\R^3$ is a subset of $k$ points that a plane
strictly separates from the rest of $P$. We prove that $n$ points in $\R^3$
have $O(nk^{3/2-\eps})$ $k$-sets for some absolute constant $\eps>0$ and all
$1\le k\le n/2$. This improves the $O(nk^{3/2})$ bound of Sharir,
Smorodinsky and Tardos [DCG 2001]. For odd $n$ and points in general position,
it follows that there are only $O(n^{5/2-\eps})$ halving triangles. More
generally, we bound the number of triangles that have between $j$ and $j+b-1$
points below their planes by $O(n(j+b)^{3/2-\eps}b^{1/2+\eps})$.

\end{abstract}

\clearpage

\section{Introduction}\label{sec:intro}

A \emph{$k$-set} of a finite set $P\subset\R^3$ is a subset of $k$ points that
is strictly separated from its complement by a plane. Let $K_3(n,k)$ be the
largest number of $k$-sets of a set of $n$ points in $\R^3$. Taking complements
exchanges $k$ and $n-k$, so we assume $1\le k\le n/2$. The known bounds are
\[
  nk\,e^{\Omega(\sqrt{\log k})}\ \le\ K_3(n,k)\ \le\ O\bigl(nk^{3/2}\bigr).
\]
The lower bound is due to T\'oth~\cite[p.~193, Remark~2]{Tot01}, the upper bound
to Sharir, Smorodinsky and Tardos~\cite[Theorem~1.1]{SST01}. We improve the
exponent of the upper bound.

\begin{theorem}[$k$-sets]\label{thm:ksets}
There are absolute constants $C$ and $\eps>0$ such that every set of $n$ points
in $\R^3$ has at most $Cnk^{3/2-\eps}$ $k$-sets for every $1\le k\le n/2$.
\end{theorem}

The proof counts triangles. Let $P$ be a set of $n$ points in \emph{general
position}, by which we mean that no three points are collinear, no four are
coplanar, and no plane through three of them is vertical. The \emph{rank} of a
triangle with vertices in $P$ is the number of points of $P$ strictly below its
plane. For integers $j\ge0$ and $b\ge1$ let $t_P(j,b)$ be the number of triangles
with rank in the band $\{j,\dots,j+b-1\}$.

\begin{theorem}[Consecutive ranks]\label{thm:bands}
With the constants $C$ and $\eps$ of \cref{thm:ksets}, every set $P$ of $n$
points in general position satisfies
\[
  t_P(j,b)\le Cn(j+b)^{3/2-\eps}\,b^{1/2+\eps}\qquad(j\ge0,\ b\ge1,\ j+b\le n).
\]
\end{theorem}

For odd $n$, a triangle is \emph{halving} if its plane has $(n-3)/2$ points on
each side. By \cref{thm:bands} with $b=1$, the number of halving triangles is
$O(n^{5/2-\eps})$. The previous bound was $O(n^{5/2})$ \cite[Section~3]{SST01}.
T\'oth \cite[Theorem~3]{Tot01} constructed sets with
$n^2e^{\Omega(\sqrt{\log n})}$ halving planes. Whether $n^{2+o(1)}$ is
an upper bound is an open question \cite[Question~8.2]{Gu26}.

The main step concerns wide bands. Let $f(n,w)$ be the largest number of
triangles with rank in a band of $w$ consecutive integers, over all sets of $n$
points in general position and all such bands. The bound
$f(n,w)=O(n^{5/2}\sqrt w)$ is recorded, in the dual setting of levels in
arrangements, by Chan, Cheng and Zheng~\cite[Lemma~5.1]{CCZ23}. We show that its
constant tends to zero as $n/w$ grows.

\begin{theorem}[Saving in a wide band]\label{thm:wide}
For every $c>0$ there is a number $r_c$ such that
\[
  f(n,w)<c\,n^{5/2}\sqrt w\qquad\text{whenever } n/w\ge r_c .
\]
\end{theorem}

\Cref{thm:wide} is proved in
\cref{sec:links,sec:corners,sec:estimates,sec:charts,sec:geometry,sec:strips}. It
gives an arbitrarily small constant factor, uniformly in $n$ and $w$. In
\cref{sec:sampling} we fix one ratio at which
this factor is small enough. Counting triangles in both orientations, we show that enlarging a band
about its center by a fixed factor $L$ multiplies the count by at least $2\sqrt L$, as long as the new
width is at most $n$. Iterating on the same set of points up to width comparable to $j+b$ gives the
power saving in \cref{thm:bands}. We do not optimize $\eps$. \Cref{sec:overview} describes the main ideas.

\Cref{thm:ksets} follows from \cref{thm:bands}. A plane that cuts off a $k$-set can be
moved until it passes through three points. This charges the $k$-set to one side of the plane of a
triangle, which contains between $k-3$ and $k$ points, and each such side is
charged at most eight times. For points in general position Andrzejak and
Welzl~\cite[Remark~5]{AW03} give an exact formula for the number of $k$-sets in terms of
two such counts. We need only an upper bound, and we prove it at the end of \cref{sec:sampling}.

\subsection{Related work}\label{sec:related}

\paragraph{The plane.}
Dey~\cite[Theorem~3.3]{Dey98} proved that $n$ points in general position in the plane
have $O(nk^{1/3})$ $k$-sets for $1\le k\le n/2$. Two preprints of 2026 improve the
bound to $O(nk^{1/3-\eps_0})$ for an absolute $\eps_0>0$
\cite[Corollary~1.3]{OA26} and to $O_\delta(nk^\delta)$ for every $\delta>0$
\cite[Theorem~1.3]{Gu26}.

Our proof follows the strategy of~\cite{OA26}, where a crossing estimate that is nearly tight
at one scale leads to a contradiction in thin strips, and the saving at this scale gives a power. The height ranks
of \cref{sec:height-ranks} are also taken from there. There are two main differences. In space the crossing lemma is too weak, and we
replace it by an inequality for pairs of consecutive edges in a plane section (\cref{prop:corner-inequality}).
Moreover, we work at a finite scale and do not pass to limiting measures.

Gu's bound rests on a packing theorem \cite[Theorem~1.4]{Gu26} for a line that rotates
while keeping $k$ points below it. Among any $m$ disjoint intervals of slopes, there is one during which at
most an $O_\delta(m^{-1+\delta})$ proportion of the points change sides. In our
plane sections a vertex has two labels and a position in each of two orders, and there is
no common separating line. For $m$ disjoint intervals of slopes, we bound the total number of pairs of a vertex and an interval in which it has an edge. The proof uses the two
orders and the bound $O(n^{5/2}\sqrt w)$ (\cref{prop:active}).

\paragraph{Three and four dimensions.}
For $t$ halving triangles, Sharir, Smorodinsky and
Tardos~\cite[Section~3]{SST01} compare two estimates for the number of pairs of halving
triangles $pab$, $pcd$ such that $ab$ pierces $pcd$. This number is at least of order
$t^2/n$ when $t$ is large compared with $n^2$, and at most $O(n^4)$. We use these two counts for a band of ranks, allowing also contacts at common endpoints, and
study point sets for which both estimates are nearly tight.

Paths of two edges in a section have been used for point sets in $\R^4$.
Matou\v{s}ek, Sharir, Smorodinsky and Wagner~\cite[p.~185]{MSSW06} draw such
paths with at most four possible middle labels for each pair of ends, and
Sharir~\cite[Section~3.1]{Sharir10} recombines paths at a common vertex and joins
the new ends by a segment. We keep the recombined paths on the original edges. The
size of any family of paths is then bounded in terms of the crossings \emph{within} that family. We apply this
to families that lie in thin strips.

\paragraph{Bands and pseudoplanes.}
The algorithm of Chan, Cheng and Zheng~\cite[Section~5]{CCZ23} meets bands of
consecutive levels in its recursive subproblems even if one level is requested.
\Cref{thm:bands} improves their bound $O(n^{5/2}\sqrt w)$ for $w$ consecutive levels by a
factor of order $(n/w)^\eps$. For half-spaces that point in different directions, the
bound of Chan~\cite[Lemma~3.3]{Cha10} for a band has an additional term for local
extrema. For arrangements of pseudoplanes, Sharir and Ziv~\cite[Theorem~3.15]{SZ20} bound
the complexity of a single level $k\ge1$ by $O(nk^{5/3})$. Our proof uses the linear
equation of a plane, so it does not directly apply to pseudoplanes. Agarwal, Aronov, Chan and Sharir~\cite[proof of Theorem~3.1]{AACS}
used sampling to pass from a bound that is uniform in the rank to one for shallow levels
of planes.

\section{Technical overview}\label{sec:overview}

We explain the proof of \cref{thm:wide}. Let $I$ be a band of $w$ consecutive ranks,
and call a triangle with rank in $I$ a \emph{target}. Put
\[
  r=\frac nw,\qquad N=n^2,\qquad M=n^2w,\qquad T=n^{5/2}\sqrt w=N^{3/4}M^{1/2}.
\]
Here $N$ bounds the number of pairs of points, and $M$ bounds the number of ways
to choose a pair and a rank in $I$. We suppose that there are at least $cT$ targets and derive a contradiction when $r$
is large. We write $A\sm B$ or $B\gm A$ if $A\le CB$ for an absolute constant $C$, and $A\smc B$ or $B\gmc A$ if $C$ may depend on $c$. The symbols $O_c$ and $\Omega_c$ are used in the same way. The distance of an integer $q$ from $I$ is $\dist(q,I)$. The \emph{slope} of a plane, and of a triangle in it, is the slope of the line in which the plane meets the planes $x=\mathrm{const}$.

We first recall why there are only $O(T)$ targets. Then we pass to a plane section. The targets become the edges of a graph, and we count certain pairs of consecutive edges, which we call corners. There are two main statements about them. With a number $\sigma>0$ that depends only on $c$,
\[
  \#\{\text{targets}\}\ge cT\quad\Longrightarrow\quad\#\{\text{corners}\}\ge\sigma T,
\]
and every family of $e$ corners with $v$ vertices and $X$ crossings satisfies, up to a smaller term,
\[
  e\sm v^{3/4}X^{1/4}.
\]
For the family of all corners the second statement gives $O(T)$ again. But it holds for every part of the graph, and we find parts for which the bounds add up to much less than $T$.

\subsection{The bound \texorpdfstring{$O(T)$}{O(T)}}

Fix a point $p$ and project the targets $pab$ from $p$ to a plane $x=\mathrm{const}$ beyond $p$. The edge $ab$ appears as a segment if $a$ and $b$ both come after $p$ in the $x$-order, as a ray if $p$ is between them, and not at all if both come before $p$. Let $r_p$ be the number of rays and $Y_p$ the number of pairs of edges that meet, including pairs with a common end. We call these pairs contacts. Every target gives a ray at exactly one of its vertices, so
\[
  \#\{\text{targets}\}=\sum_pr_p .
\]

\paragraph{Many rays force many contacts.}
Consider the targets with a common edge $pq$, and turn a plane about the line $pq$. Let $\kappa$ be the number of points below the plane. When the plane passes a point, $\kappa$ goes up or down by one, depending on the side of the point. The targets of rank $j$ are the steps of $\kappa$ between $j$ and $j+1$, and these alternate:
\[
  j\to j+1,\qquad j+1\to j,\qquad j\to j+1,\qquad\dots
\]
In the picture this means that the segments and rays of one rank at a vertex, ordered by slope, go alternately in the direction of smaller $y$ (to the left) and of larger $y$ (to the right) (\cref{lem:alternation}). So we can link them into convex paths.
At most two ends per rank at a vertex remain unjoined. Thus all but $O(nw)$ rays lie on paths
unbounded on both sides. If there are $d$ such paths, at most $nwd$ pairs are disjoint. To see why,
fix one path and choose a slope strictly between its two ray slopes, avoiding the slopes of all edges.
Every path that lies strictly above it must pass this slope at a join. Each vertex and rank can supply
only one such join (\cref{lem:rays}). Consequently
\[
  r_p\le2d+2nw,\qquad \binom d2\le Y_p+nwd,\qquad r_p\sm\sqrt{Y_p}+nw.
\]

\paragraph{A segment meets few targets.}
At a contact, look along the ray from $p$ that meets both segments $ab$ and $cd$. If it meets $ab$
first, then $ab$ meets the triangle $pcd$, even in case of a tie. We charge the contact to $ab$.
A segment and a triangle that it meets determine the contact up to the three choices for $p$.

At most $n^2$ targets contain $a$ or $b$. To count the others, project along a slightly perturbed
line through the pierced triangles. This line projects to a point $o$. We count the projected targets that contain $o$ by moving
a point from far away to $o$. At a projected edge $pq$ it enters the targets on one side and leaves
those on the other. For one rank, the signs of the sides alternate in slope order except for at most
one reversal (\cref{lem:piercing}). So the count changes by at most $2w$ at each of at most $n^2/2$
edges. This gives $O(n^2w)$ targets per segment. Therefore
\[
  \sum_pY_p\sm n^4w,\qquad
  \sum_pr_p\sm\Bigl(n\sum_pY_p\Bigr)^{1/2}+n^2w\sm T.
\]

\paragraph{A plane that meets many targets.}
Suppose that there are at least $cT$ targets. At most $\delta n^2$ segments have ends less than
$\delta n$ positions apart in the $x$-order. The contacts charged to these segments contribute at most
$O(\sqrt\delta\,T)$ to the sum of the square roots. Take $\delta$ a small constant times $c^2$.
The remaining contacts must account for a constant fraction of the bound. Each involves a target
$pab$ with a long edge $ab$. By Cauchy--Schwarz, a constant fraction of all targets must have such
an edge (\cref{lem:section}). Each of these meets at least $\delta n$ of the planes $x=\mathrm{const}$,
one chosen in each gap of the $x$-order. Some plane thus meets $\Omega(c^3T)$ targets.

\subsection{Corners in a plane section}\label{sec:overview-corners}

The targets define a graph $\G$ in this plane. Its vertices are the \emph{sites} $X_{ab}$, the
points where a segment $ab$ meets the plane. Here $a$ is always on the side $x>x_0$ and $b$ on the side $x<x_0$. The edges of $\G$ are the traces of the
targets. It has at most $N$ vertices and $\Omega(c^3T)$ edges.

The edges of one rank at a site again alternate between left and right. We link them into convex paths as before, or into concave paths if we reverse the order of slopes. A path can only start at a site with the first edge of some rank. So all edges can be partitioned into at
most $M$ convex paths, and also into at most $M$ concave paths. Consider a crossing of two edges, and take the convex path of the edge with the smaller slope and the concave path of the other edge. The function
\[
  (\text{height of the convex path})-(\text{height of the concave path})
\]
is convex, and at the crossing it changes from positive to negative. A convex function does this at most once. So the two paths determine the crossing, and $\G$ has at most $M^2$ crossings.

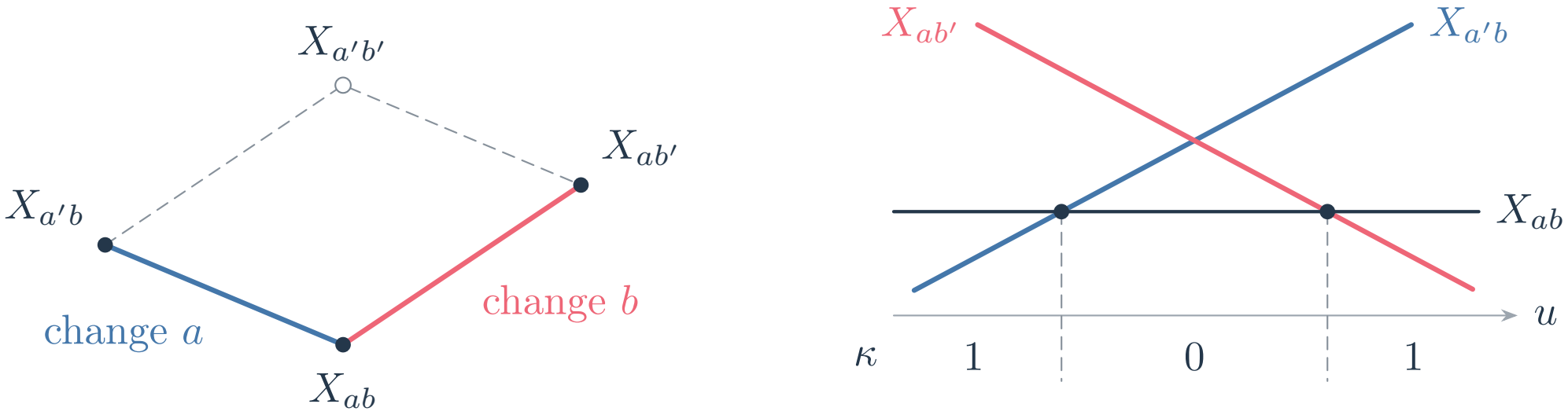
\begin{figure}[t]
\centering
\begin{tikzpicture}[font=\small, line cap=round, line join=round,
    actual/.style={line width=1.2pt}, guide/.style={densely dashed,ink!55}]
  \begin{scope}[x=1cm,y=.84cm]
    \coordinate (x) at (0,0);
    \coordinate (a) at (-2,1);
    \coordinate (b) at (2,1.6);
    \coordinate (o) at (0,2.6);
    \draw[guide] (a)--(o)--(b);
    \draw[tolblue,actual] (a)--(x);
    \draw[tolred,actual] (x)--(b);
    \fill[ink] (x) circle (1.85pt) node[below=3pt] {$X_{ab}$};
    \fill[ink] (a) circle (1.85pt) node[above left=1pt] {$X_{a'b}$};
    \fill[ink] (b) circle (1.85pt) node[above right=1pt] {$X_{ab'}$};
    \draw[ink!60,fill=white] (o) circle (1.85pt) node[above=2pt,text=ink] {$X_{a'b'}$};
    \node[tolblue,below left=1pt] at (-1,.5) {change $a$};
    \node[tolred,below right=1pt] at (1,.8) {change $b$};
  \end{scope}
  \begin{scope}[shift={(6.9,1.12)},x=1.72cm,y=.46cm]
    \draw[ink!45,thin,-{Stealth[length=4pt]}] (-1.32,-1.9)--(1.73,-1.9) node[right,text=ink] {$u$};
    \draw[guide] (-.5,0)--(-.5,-3.1) (.8,0)--(.8,-3.1);
    \draw[tolblue,actual] (-1.22,-1.44)--(1.21,3.42) node[right] {$X_{a'b}$};
    \draw[tolred,actual] (-.91,3.42)--(1.51,-1.42);
    \node[tolred,left] at (-.91,3.42) {$X_{ab'}$};
    \draw[ink,thick] (-1.32,0)--(1.54,0) node[right] {$X_{ab}$};
    \fill[ink] (-.5,0) circle (1.85pt) (.8,0) circle (1.85pt);
    \node[ink] at (-.93,-2.65) {$1$};
    \node[ink] at (.15,-2.65) {$0$};
    \node[ink] at (1.22,-2.65) {$1$};
    \node[ink,left] at (-1.32,-2.65) {$\kappa$};
  \end{scope}
\end{tikzpicture}
\caption{Left: a corner at $X_{ab}$. The dashed path is the only other path of this kind
with the same ends. Right: the heights of the three sites above a line of slope $u$ through $X_{ab}$, as $u$ increases. The number $\kappa$ of points
below the plane through $a$, $b$ with slope $u$ changes by one at each edge.}
\label{fig:corner}
\end{figure}

The crossing lemma says that a graph with $N$ vertices and $M^2$ crossings has, up to a smaller term, at most
\[
  N^{2/3}\,(M^2)^{1/3}=(nw)^{1/6}\,T
\]
edges, up to a constant factor. This is too weak. The crossing lemma ignores that a site has two labels. The trace of a triangle joins two sites that share one label,
\[
  X_{ab}\,\text{---}\,X_{a'b}\ \ (\text{the edge changes }a)\qquad\text{or}\qquad X_{ab}\,\text{---}\,X_{ab'}\ \ (\text{the edge changes }b).
\]
We use paths of two edges that change both labels. A \emph{corner} is a pair of edges at a site $X_{ab}$ that are
consecutive among the edges of one rank in the order of slopes, the first changing $a$ and the second changing
$b$. We call $X_{ab}$ its \emph{pivot}. See \cref{fig:corner}.

\paragraph{There are many corners.}
Let $e_\G$ be the number of corners. We explain why $e_\G\ge\sigma T$, with $\sigma>0$ depending only on $c$ (\cref{prop:many-corners}). The edges that change $a$ and those that change $b$ are treated in the same way. We consider the first kind, and draw these edges separately for each $b$. The edges of one rank at a site form a list in the order of slopes. After each run of edges that change $a$, except the last run of the list, there is an edge that changes $b$, and this gives a corner. Let $R_b$ be the number of runs in the drawing of $b$. Then
\[
  \sum_bR_b\le M+e_\G ,
\]
and the edges of the drawing form at most $R_b$ convex and at most $R_b$ concave paths. The drawing has at most $n$ sites. The crossing lemma and H\"older's inequality bound the number of these edges, up to a constant factor and smaller terms, by
\[
  \sum_b(nR_b)^{2/3}\le n\Bigl(\sum_bR_b\Bigr)^{2/3}\le n(M+e_\G)^{2/3}.
\]
If this is at least of order $c^3T$, then $e_\G\gmc(T/n)^{3/2}=r^{-1/4}T$, since $M=r^{-1/2}T$ is smaller. 

The loss comes from allowing $n$ sites in one drawing. To obtain smaller drawings, order the sites
in each column (fixed $b$) and each row (fixed $a$) by height above a line of slope $u$. Let $i,j$ be
the positions of $X_{ab}$ in its column and row, starting at zero. Then $i+j$ is the number of points
below the plane of slope $u$ through $a,b$. An edge that changes $a$ exchanges two adjacent column
positions. The key is that its ends have the \emph{same row position} $j$, which does not change.

Choose a large integer $D$ in terms of $c$, with $D\le r$. For a fixed column put the row positions
$j$ into blocks of $H=Dw$ consecutive integers. Retain sites
whose levels $i+j$ lie in a belt of $O(H)$ integers around $I$. The ends of every column edge stay
together in one block, but only $O(H)$ sites of the column can be in a block at a time, since
$i=(i+j)-j$. See \cref{fig:blocks}.

Only $O(n^{5/2}\sqrt H)$ events take place near the belt. Averaging over the belt width and the block shift gives
$O(n^{5/2}/\sqrt H)$ entries and exits in total. We cut the sweep
of each group after every $H$ changes. Let $v_d$ count the sites in drawing $d$, counting a returning
site anew, and let $B_d$ count its runs. Then (\cref{lem:belt,lem:edges-corners})
\[
  v_d\sm H,\qquad \sum_dv_d\sm\frac T{\sqrt D\,w},\qquad
  \sum_d B_d\le w\sum_d v_d+e_\G\sm\frac T{\sqrt D}+e_\G .
\]
For the last bound, each interval of presence and each rank give at most one run that need not end in a corner. As before, the number of edges is, up to smaller terms, at most of order
\[
  \sum_d(v_dB_d)^{2/3}\le\Bigl(\sum_dv_d^2\Bigr)^{1/3}\Bigl(\sum_dB_d\Bigr)^{2/3}
  \sm\bigl(\sqrt D\,T\bigr)^{1/3}\Bigl(\frac T{\sqrt D}+e_\G\Bigr)^{2/3}.
\]
Without $e_\G$ the right side is $D^{-1/6}T$, which is less than the number of edges if $D$ is large. So $e_\G\ge\sigma T$.

\subsection{The corner inequality}

Let a family of $e$ corners use $v$ sites as pivots and other ends, and let $X$ be the number of crossings among its edges. We explain the inequality
\begin{equation}\label{eq:overview-corners}
  e\sm v^{3/4}X^{1/4},
\end{equation}
which holds up to a term $O(v)$ (\cref{prop:corner-inequality}). For $v=N$ and $X=M^2$ the right side is $T$. The extra
factor $(nw)^{1/6}$ has disappeared, and nothing is left to spare.

\paragraph{Free choice of pairs.}
Let $X_{ab}$ be the pivot of the corners $(U_1,V_1),\dots,(U_q,V_q)$, where $U_i$ is the other end of the first edge and $V_i$ is the other end of the second edge. For all $i$ and $j$ the path
\[
  U_i\,\text{---}\,X_{ab}\,\text{---}\,V_j,\qquad U_i=X_{a'b},\quad V_j=X_{ab'},
\]
changes both labels. Its two ends determine the pivot up to two possibilities, $X_{ab}$ and $X_{a'b'}$. So every pair of ends occurs at most twice, whichever $U_i$ we join to whichever $V_j$.

\paragraph{Select first, then pair.}
We select every site with probability $p$. Consider a pivot with $q$ corners. On average,
\begin{align*}
  &p^2q\quad\text{of its corners }(U_i,V_i)\text{ have two selected ends},\\
  &pq\quad\text{of the }U_i\text{ and }pq\text{ of the }V_j\text{ are selected}.
\end{align*}
If we join the selected $U_i$ and $V_j$ in pairs only after the selection, we obtain about $pq$ paths instead of $p^2q$. This works if $pq$ is not small. The pivots with $pq<8$ have together at most $8v/p$ corners. We take $p=16v/e$, and then these are at most half of all corners.

The pairs of ends are the edges of a new graph on the selected sites. We use only pivots that are not selected, and near a pivot the paths can be redrawn such that they do not cross there (\cref{fig:pairing}). At any other crossing two edges of the family cross, and each of them must have a selected end. This has probability $O(p^2)$. So the new graph has about
\[
  pv\ \text{vertices},\qquad pe\ \text{edges},\qquad\text{and at most about}\quad p^2X\ \text{crossings}.
\]
The crossing lemma gives
\[
  (pe)^3\sm(pv)^2\cdot p^2X,\qquad\text{that is,}\qquad e^3\sm p\,v^2X .
\]
For $p=16v/e$ this is $e^4\sm v^3X$, which is \cref{eq:overview-corners}.

\subsection{The gain from thin strips}\label{sec:strip-model}

We now divide the corners into families with few sites and few crossings. In this subsection we imagine that the drawing is evenly
distributed in the unit square. By this we mean that a square of side $\rho$ contains a proportion of order $\rho^2$ of everything that we count. For example, it contains
\[
  O(\rho^2N)\ \text{sites}\qquad\text{and}\qquad\Omega(\sigma\rho^2T)\ \text{corners}.
\]
We fix one square of small side $\rho$. The parameters are chosen in the order $c,s,\rho,r$, where $s$ is large, $\rho$ is small and $r$ is large in terms of the parameters before them.

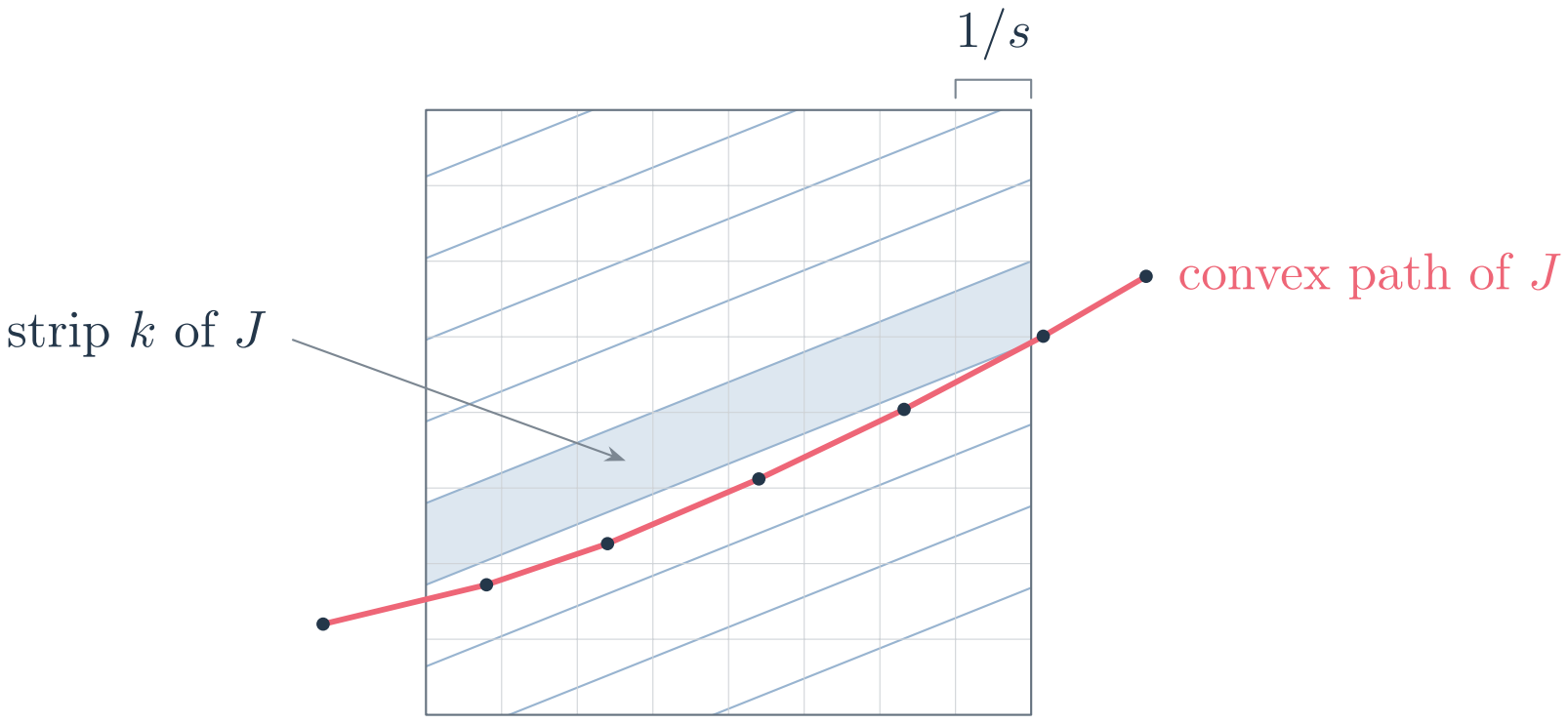
\begin{figure}[t]
\centering
\begin{tikzpicture}[font=\small,line cap=round,line join=round,scale=4.1]
  \begin{scope}
    \clip (0,0) rectangle (1,1);
    \fill[tolbluetint] (-.3,.095)--(1.3,.735)--(1.3,.870)--(-.3,.230)--cycle;
    \foreach \y in {-.31,-.175,-.04,.095,.230,.365,.5,.635,.77,.905}
      \draw[tolblue!55,thin] (-.3,\y)--(1.3,{\y+.64});
  \end{scope}
  \draw[ink!22,very thin] (0,0) grid[step=.125] (1,1);
  \draw[ink!70] (0,0) rectangle (1,1);
  \draw[tolred,line width=1.1pt] (-.17,.150)--(.10,.215)--(.30,.283)--(.55,.390)--(.79,.505)--(1.02,.626)--(1.19,.725);
  \foreach \p in {(-.17,.150),(.10,.215),(.30,.283),(.55,.390),(.79,.505),(1.02,.626),(1.19,.725)}
    \fill[ink] \p circle (.011);
  \node[tolred,anchor=west] at (1.21,.725) {convex path of $J$};
  \draw[ink!60,thin,-{Stealth[length=4pt]}] (-.22,.62)--(.33,.42);
  \node[ink,anchor=east] at (-.23,.63) {strip $k$ of $J$};
  \draw[ink!60,thin] (.875,1.02)--(.875,1.05)--(1,1.05)--(1,1.02);
  \node[ink,above] at (.9375,1.05) {$1/s$};
\end{tikzpicture}
\caption{The strips of one window $J$ in a square. The directions of $J$ differ by at most $1/s$, and a convex path of $J$ stays in a bounded number of strips. The width of the strips is $1/s$ times the side of the square.}
\label{fig:strips}
\end{figure}

\paragraph{The strips.}
A \emph{window} is a set of edges that are consecutive in the order of slopes. We divide the edges into about $s$ windows $J$ such that the directions in each of them differ by at most $1/s$. For every $J$ we cut the small square into $O(s)$
strips of width $\rho/s$ in the direction of $J$, as in \cref{fig:strips}. Within the square, a convex or concave path of edges of $J$ stays in a bounded number of these strips.

We assign a corner to $i=(J,\text{strip})$ if both of its edges are in $J$ and its pivot is in the strip. We only count corners whose pivot is in the concentric square of side $\rho/2$. For a given slope, a site and a rank, at most one corner has edges on both sides of this slope. So all but $O(sM)$ corners have both edges in one window. All edges together have length $O(M)$, because they form at most $M$ convex paths, so there are $O(sM/\rho)$ corners with an edge longer than $\rho/s$. Both numbers are negligible, since $M=r^{-1/2}T$ and $r$ is chosen last. We discard these corners.

\paragraph{The computation.}
Let the corners of $i$ use $x_iN$ sites, and let their edges lie on $y_iM$ convex and concave paths of $J$. Then these edges have at most $y_i^2M^2$ crossings, and by \cref{eq:overview-corners} the number of corners of $i$ is
\[
  O\bigl((x_iN)^{3/4}(y_i^2M^2)^{1/4}\bigr)=O\bigl(x_i^{3/4}y_i^{1/2}\,T\bigr).
\]
We show below that
\[
  \max_ix_i\sm\frac{\rho^2}s,\qquad \sum_ix_i\sm s^{1/3}\rho^2,\qquad \sum_iy_i\sm\rho .
\]
These three bounds are sufficient, because
\begin{align}
  \sum_ix_i^{3/4}y_i^{1/2}
  &\le\bigl(\max_ix_i\bigr)^{1/4}\Bigl(\sum_ix_i\Bigr)^{1/2}\Bigl(\sum_iy_i\Bigr)^{1/2}\notag\\
  &\sm\Bigl(\frac{\rho^2}s\Bigr)^{1/4}\bigl(s^{1/3}\rho^2\bigr)^{1/2}\rho^{1/2}=s^{-1/12}\rho^2.\label{eq:overview-gain}
\end{align}
So the number of corners that we count is at least $\Omega(\sigma\rho^2T)$ and at most $O(s^{-1/12}\rho^2T)$. This is a contradiction for
large $s$.

\paragraph{First bound: the sites in one strip.}
A strip and the edges of its corners are covered by $O(s)$ squares of side $\rho/s$. Hence
\[
  x_iN\sm s\cdot\Bigl(\frac\rho s\Bigr)^2N=\frac{\rho^2}s\,N .
\]

\paragraph{Second bound: the sites in all strips.}
Call a site \emph{active} in $J$ if it has an edge in $J$. The sum $\sum_ix_iN$ counts a site a bounded number of times for every window in which it is active. By the even distribution it is enough to show for the whole drawing that
\[
  \#\{(X_{ab},J):\ X_{ab}\text{ is active in }J\}\sm s^{1/3}N .
\]
The trivial bound is $O(sN)$. Use the same belt as in the corner count, this time with
$H=\lceil ns^{-2/3}\rceil$. By \cref{lem:positions,lem:belt} only $O(nH)$ sites are in the belt at the
start of a window, and there are only $O(n^{5/2}/\sqrt H)$ entries over the whole sweep. An active
site either starts in the belt or enters it, so the total is
\[
  O\bigl(s\cdot nH+n^{5/2}/\sqrt H\bigr)=O(s^{1/3}n^2).
\]

\paragraph{Third bound: the paths in all strips.}
Each path meets a bounded number of strips. So $\sum_iy_iM$ is at most a constant times the number of paths that contain an edge of one of our corners. Such a path starts inside the small square or enters it from outside.
\begin{itemize}
  \item At a site that is active in $J$, at most $w$ paths of $J$ of either kind start, one for each rank. By the second bound the number of paths that start inside is
  \[
    O\bigl(w\cdot s^{1/3}\rho^2N\bigr)=O\bigl(s^{1/3}\rho^2M\bigr)\le O(\rho M)\qquad\text{if }\rho\le s^{-1/3}.
  \]
  \item A path that enters from outside comes within distance $\rho/s$ of the concentric square of side $\rho/2$, so it has length of order at least $\rho$ in the small square. All paths together have length $O(\rho^2M)$ there, by the even distribution. So the number of these paths is
  \[
    O\Bigl(\frac{\rho^2M}\rho\Bigr)=O(\rho M).
  \]
\end{itemize}

\subsection{Coordinates with an even distribution}

The sites need not be evenly distributed in the section. All of them could lie near a line, and
then a single strip might contain most of them. We replace the position of a point by new coordinates in which the drawing is spread out.

\paragraph{Height ranks.}
We divide the edges into at most $m$ windows, where $m$ depends only on $c$. These are not the $s$ windows of \cref{sec:strip-model}. We extend the convex paths of a window $J$ across the whole plane, keeping their slopes in a small interval around those of $J$, disjoint from the other intervals. We add lines to bring the number of paths to $M$. The \emph{height rank} of a point $z$ is, up to a smoothing that makes it continuous,
\[
  R_J(z)=\text{proportion of the paths of }J\text{ that pass below }z .
\]
Let $A$ and $B$ be two different windows. An extended path of $A$ and one of $B$ meet exactly once, since one of them always has the larger slope. This has two consequences (\cref{lem:charts,lem:square-crossings}).
\begin{align*}
  &(R_A,R_B)\text{ is a homeomorphism of the plane onto }(0,1)^2,\\
  &\text{a square of side }h\ge1/M\text{ in these coordinates contains }O(hM\cdot hM)\text{ crossings of }A\text{ and }B.
\end{align*}
For the second line, let the $i$-th \emph{level} of $A$ be the $i$-th lowest of the extended paths of $A$ at every position. It is again a path with slopes in the range of $A$. So a level of $A$ and a level of $B$ meet exactly once, and only $O(hM)$ levels of $A$ and $O(hM)$ levels of $B$ occur in the square. Moreover, all edges together have length $O(M)$ in the new coordinates (\cref{lem:variation}). Indeed, the height of a concave path of $\G$ minus the height of an extended path is a concave function. So along the concave path, the extended path passes at most once from above to below and at most once back. Each height rank thus has total variation at most $2$ along a concave path, and there are at most $M$ concave paths. The length of a curve is at most the sum of the variations of its two coordinates.

\paragraph{Finding three pairs of windows.}
Divide each height rank into intervals of length $h$ with a random shift. Only $O(mM/h)$ corners
are lost on average if we require both legs to be in one window and to stay together in one interval
of every rank. This is negligible since $r$ is chosen after $h$. A remaining corner determines one
square in each chart. If two such corners have crossing legs, they determine the same squares:
the crossing point belongs to both corners.

We want many corners spread out in three charts $F,G,H$ formed by six windows in order of slope.
We also want to compare distances in the three charts. For a chart $A=(R_i,R_j)$, $i<j$, a rank
$R_k$ with $k$ outside $[i,j]$ is monotone in each coordinate of $A$. A monotone function can grow fast
only in a small set. More precisely, except in $O(1/(\Lambda h^2))$ squares we have
\[
  |R_k(x)-R_k(y)|\le\Lambda\max\{h,|A(x)-A(y)|\}
\]
for every $x$ mapping into the square and every $y$ (\cref{lem:monotone-plane}).

Call a square bad if it fails this test for any such $k$ with $\Lambda=m^4$, or contains more than
$m^3 h^2T$ remaining corners. There are only $O(m^{-3}h^{-2})$ bad squares per chart. Count a crossing
of windows $i,j$ only in their own chart. By the crossing bound per square, the bad squares in all
charts together account for at most
\[
  O\bigl(m^2\cdot m^{-3}h^{-2}\cdot h^2M^2\bigr)=O(M^2/m)
\]
crossings. There are also $O(m^{-1/3}M^2)$ crossings within windows by \cref{lem:windows}.

For each corner consider the index intervals $[i,j]$ of the pairs for which its square is not bad.
If there are no three disjoint intervals, two indices suffice to meet every interval. Taking these
indices as singletons and the gaps as separate groups gives at most five groups. No pair within a
group is good. Assign the corner the group number of its window, using a fixed rule for choosing the
groups. At a crossing the two corners use the same groups, since their squares agree in every chart.
Thus among corners of one group number we see only crossings within windows or in bad squares.
By \cref{eq:overview-corners} these five families together contain only $O(m^{-1/12}+r^{-1/2})T$
corners. Taking $m$ large and using the pigeonhole principle gives the same three pairs for
$\Omega_c(T)$ corners (\cref{prop:six-windows}).

\paragraph{A good square.}
Work in the first chart $F$. Give mass $1/T$ to the pivot of each of the selected corners, counting
multiplicity. The measure $\nu$ so obtained has total mass $\Omega_c(1)$, and $\nu(D)\le m^3|D|$
on every grid square and its dyadic ancestors, where $|D|$ is area. The model of
\cref{sec:strip-model} also needs upper bounds on sites, edge length and active sites. Put these into
a measure $\mu$ by dividing their counts by $N$, $M$ and $s^{1/3}N$, respectively. The last count
uses the angular windows for the strips, chosen in the affine coordinates below. The total mass is
$O(1)$, and the number of path starts is controlled by the active sites.

We look for a square $S$ of side $\rho\le s^{-1/3}$ in which each of the $b^2$ equal tiles $D$ has
\[
  \nu(D)\gmc|D|,\qquad \mu(D)\smc |D|,
\]
where $b$ is of order $s$ with a large constant factor. To get both bounds, take
$\omega=\nu-\beta\mu$ with $\beta$ small. Some square of small fixed side has $\omega$-density at
least a positive constant $d$. If a tile has density below $d/2$, another tile has density at least
$\Omega_c(s^{-2})$ above the current density. Pass to that tile and repeat. Since the density is
bounded by $m^3$, the number of steps is bounded in terms of $c,s$ alone. We can choose $h$ in
advance so that no tile is smaller than an $h$-square (\cref{lem:good-region}).

\subsection{Straight strips}\label{sec:straight-strips}

The strips have to be straight in the original plane. We will find a grid of $s^2$ affine squares $Q$
there such that for a positive proportion of them, $F(Q)$ contains at least one whole tile of $S$.
The difficulty is that $F(Q)$ might be long and thin. This is where we use the two other charts.

\paragraph{Distances are comparable.}
The three chosen pairs are separated, so the monotonicity test above compares $F$ with each of $G,H$
in both directions at every retained pivot. Every tile contains such a pivot. By the triangle
inequality the comparisons extend to all points with $F$-images in $S$, up to an additive error of
order the tile side $\ell=\rho/b$ (\cref{lem:comparison}).

\paragraph{Three directions.}
There are three directions in which we know the signs of all changes. A move to the right along a line with a larger slope than all paths of $J$ increases $R_J$, and along a line with a smaller slope than all of them it decreases $R_J$. We take one direction with a slope between the windows of $F$ and those of $G$, one between $G$ and $H$, and one with a larger slope than the windows of $H$. The middle direction is a positive combination of the two others. In suitable affine coordinates the three directions therefore point to the right, along the diagonal, and up. Both coordinates of each map then change as follows, where $+$ means that they increase:
\[
\begin{array}{c|ccc}
   &\text{right}&\text{diagonal}&\text{up}\\ \hline
 F&+&+&+\\
 G&-&+&+\\
 H&-&-&+
\end{array}
\]

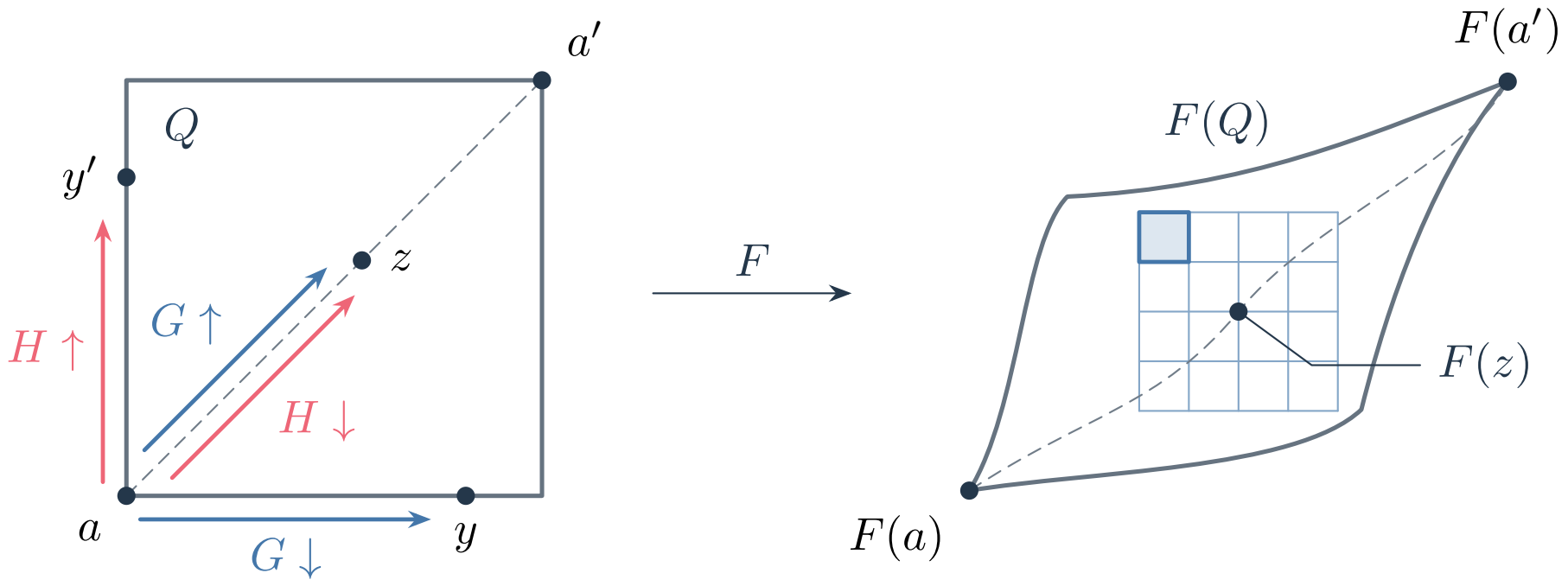
\begin{figure}[t]
\centering
\begin{tikzpicture}[font=\small,line cap=round,line join=round,
  comp/.style={-{Stealth[length=5pt]},line width=.9pt},
  edge/.style={line width=.95pt},kdot/.style={circle,inner sep=1.4pt,fill=ink}]
  \begin{scope}[x=1.06cm,y=1.06cm]
    \coordinate (a) at (0,0);
    \coordinate (b) at (3,3);
    \coordinate (z) at (1.7,1.7);
    \draw[edge,ink!70] (a) rectangle (b);
    \draw[densely dashed,ink!65] (a)--(b);
    \draw[comp,tolblue] (.1,-.17)--(2.2,-.17) node[midway,below] {$G\downarrow$};
    \draw[comp,tolred] (-.17,.1)--(-.17,2.0) node[midway,left] {$H\uparrow$};
    \draw[comp,tolblue] (.13,.33)--(1.45,1.65) node[midway,above left=-1pt] {$G\uparrow$};
    \draw[comp,tolred] (.33,.13)--(1.65,1.45) node[midway,below right=-1pt] {$H\downarrow$};
    \node[kdot,label=below left:$a$] at (a) {};
    \node[kdot,label=above right:$a'$] at (b) {};
    \node[kdot,label=right:$z$] at (z) {};
    \node[kdot,label=below:$y$] at (2.45,0) {};
    \node[kdot,label=left:$y'$] at (0,2.3) {};
    \node[ink] at (.4,2.65) {$Q$};
  \end{scope}
  \draw[-{Stealth[length=5pt]},ink] (4.03,1.55)--(5.55,1.55) node[midway,above] {$F$};
  \begin{scope}[shift={(6.45,.04)}]
    \fill[tolbluetint] (1.30,1.75) rectangle (1.68,2.13);
    \foreach \i in {0,...,4} {
      \draw[tolblue!65,thin] ({1.30+.38*\i},.61)--++(0,1.52);
      \draw[tolblue!65,thin] (1.30,{.61+.38*\i})--++(1.52,0);
    }
    \draw[tolblue,line width=.9pt] (1.30,1.75) rectangle (1.68,2.13);
    \draw[edge,ink!70] (0,0) .. controls (.9,.15) and (2.5,.15) .. (3,.62)
               .. controls (3.12,1.1) and (3.45,2.32) .. (4.12,3.13)
               .. controls (3,2.7) and (2.15,2.32) .. (.75,2.25)
               .. controls (.41,1.9) and (.39,.63) .. cycle;
    \draw[ink!65,densely dashed] (0,0) .. controls (.88,.58) and (1.46,.64) .. (2.06,1.37)
                                  .. controls (2.66,2.10) and (3.79,2.49) .. (4.12,3.13);
    \node[kdot,label=below left:$F(a)$] at (0,0) {};
    \node[kdot,label=above:$F(a')$] at (4.12,3.13) {};
    \node[kdot] at (2.06,1.37) {};
    \draw[ink,thin] (2.06,1.37)--(2.62,.96)--(3.45,.96) node[right] {$F(z)$};
    \node[ink,anchor=south] at (1.9,2.5) {$F(Q)$};
  \end{scope}
\end{tikzpicture}
\caption{Left: for $y$ on the bottom side, $G(y)\le G(a)\le G(z)$ in both coordinates. For $y'$
on the left side, $H(z)\le H(a)\le H(y')$. Right: when the image is large compared with a tile,
a whole neighborhood of $F(z)$ fits inside $F(Q)$. We use just one of its tiles (shaded).}
\label{fig:diagonal}
\end{figure}

\paragraph{How many squares contain a tile?}
Take an affine square whose $F$-image has diameter of order $\rho$ and is at distance at least
$\rho/4$ from the boundary inside $S$. Divide it into $s$ rows of $s$ equal squares $Q$. Write
$d_Q=\diam F(Q)$ and let $m_Q$ count the tiles of $S$ whose preimages lie inside $Q$, off its boundary.
We use the signs twice.

First, in $H$ the entire left side of the large square lies coordinatewise above its lower left
vertex, and the right side below its upper right vertex. The diagonal decreases in both coordinates
of $H$. Thus the $H$-distance across every row is at least the $H$-distance across the diagonal.
By comparison the $F$-distance across each row is $\Omega_c(\rho)$.

Second, let $a,a'$ be the lower left and upper right vertices of $Q$. Then $d_Q=|F(a)-F(a')|$.
Take a point $z$ on the diagonal whose image is at distance at least $d_Q/2$ from both endpoint images.
For $y$ on the bottom side, \cref{fig:diagonal} gives
\[
  |G(z)-G(y)|\ge|G(z)-G(a)|.
\]
The corresponding inequalities for the other sides use $G$ or $H$ and one of the two vertices.
If $d_Q$ is large compared with $\ell$, the distance comparisons therefore put a whole neighborhood
of radius $\Omega_c(d_Q)$ about $F(z)$ inside $F(Q)$. This gives $m_Q\gmc(d_Q/\ell)^2$ in this case.
Together the two uses of the signs give (\cref{eq:row-sum,lem:tile-count})
\[
  s\rho\smc\sum_Qd_Q\smc\ell\Bigl(s^2+\sum_Q\sqrt{m_Q}\Bigr).
\]
If $g$ squares contain a tile, then $\sum_Q\sqrt{m_Q}\le b\sqrt g$, since at most $b^2$ tiles are
counted. As $b\ell=\rho$ and $b/s$ is large, this forces $g\gmc s^2$.

\paragraph{The strips.}
Take just one tile in each of these squares. Each selected corner stays in its pivot's tile, since
both legs stay in its $h$-square. This gives $\Omega_c(\rho^2T)$ corners, with $O_c(\rho^2N/s^2)$
sites per square. We can now use straight strips of width one grid square. The three estimates in
\cref{sec:strip-model} hold as before (\cref{lem:strip-counts}):
\begin{itemize}
  \item A strip meets $O(s)$ squares $Q$, so $\max_ix_iN\smc s\cdot\rho^2N/s^2=\rho^2N/s$.
  \item All sites of these corners have their images in $S$. The upper bound for the active sites in $S$ gives $\sum_ix_iN\smc s^{1/3}\rho^2N$.
  \item At most $O_c(s^{1/3}\rho^2M)$ paths start in $S$. Every other path that we count has length at least $\rho/4$ in $S$, and the total length in $S$ is $O_c(\rho^2M)$. Each path is counted for a bounded number of strips. So $\sum_iy_iM\smc\rho M$ if $\rho\le s^{-1/3}$.
\end{itemize}
Only the directions of the paths are measured in the original plane, with respect to the affine coordinates above. Sites, starting points and lengths are measured in the new coordinates. The computation in \cref{eq:overview-gain} now gives the contradiction.

\subsection{From a constant to a power}

The proof of \cref{thm:bands} now uses just the statement of \cref{thm:wide}. We count each triangle
in both orientations, using the number of points on the negative side as its rank. Write $t^\pm(I)$
for the resulting count in a band $I$ of $b$ ranks. We will show that for some fixed odd integer
$L>1$, if $Lb\le n$ then
\[
  t^\pm(LI)\ge 2\sqrt L\,t^\pm(I),
\]
where $LI$ is the band with the same center and $L$ times the width (\cref{prop:expansion}). The
factor $2$ beyond the square root is what gives a power saving.

\paragraph{The region of a fixed triangle.}
In the space of oriented planes, the planes containing a given input point form a plane again, in
suitable coordinates. Sample the points at rate $1/w$, where $b\le w\le n$, and triangulate the
cells of their planes. We also keep four random points permanently to make the cells bounded.
Each simplex is charged to one of its vertices, an oriented triangle of the sample, so that each
vertex receives only a bounded number of charges.

Fix an oriented triangle of rank in $I$ and consider the simplex containing it, breaking ties by a
slight displacement fixed before sampling. How many input planes meet this simplex? If an unsampled
plane cuts its interior, adding the plane changes the simplex. Look at this operation backwards:
only a plane through one of the four vertices can change the simplex on deletion. There are at most
$12$ such planes. Comparing the two sampling probabilities gives an expected number of at most $12w$
planes meeting the closed simplex (\cref{lem:conflicts}).

Thus we count at least half the targets in expectation even if we use only simplices meeting at most
$36w$ planes. In one such simplex, all other points have fixed signs. Deleting them shifts all ranks
by the same amount, so the simplex contains at most $2f(36w,b)$ targets. The rank of its charged
vertex is within $36w$ of $I$, and its three points are sampled with probability $O(w^{-3})$. Hence
with $I^{+36w}$ denoting the band extended by $36w$ ranks at each end, \cref{prop:local-sampling} gives
\[
  t^\pm(I)\sm \frac{f(36w,b)}{w^3}\,t^\pm(I^{+36w}).
\]
For $w=Ab$ the fraction is $o(A^{-1/2})$ by \cref{thm:wide}, uniformly in $b$. Taking a large fixed
integer $A$ gives the claimed growth with $L=72A+1$.

\paragraph{When to stop.}
For $I=\{j,\dots,j+b-1\}$ put $D=j+b$. Enlarge the band on the same point set as many times as
possible without exceeding width $D$. The last band has width greater than $D/L$ and ranks at most
$3D/2$. There are $O(nD^2)$ oriented triangles up to this rank: each has probability $\Omega(D^{-3})$
of appearing on the convex hull of a sample at rate $1/(4D)$, which has $O(n/D)$ facets in expectation.
Choosing $0<\eps<1/2$ with $L^\eps\le2$, we conclude that
\[
  t^\pm(I)\sm (b/D)^{1/2+\eps}\,nD^2=n(j+b)^{3/2-\eps}b^{1/2+\eps}.
\]

\section{One slope for each triangle}\label{sec:links}

\paragraph{Conventions.}
In \cref{sec:links,sec:corners,sec:estimates,sec:charts,sec:geometry,sec:strips} we fix a set
$P$ of $n$ points in general position and a band $I$ of $w\le n$ consecutive ranks, and we use
$r$, $N$, $M$, $T$ as in \cref{sec:overview}. We often use the identities
\[
  M=r^{-1/2}T,\qquad N^{3/4}M^{1/2}=T .
\]
A \emph{target} is a triangle with rank in $I$, and $t$ is the number of targets. We write
$A\sm B$ if $A\le CB$ for an absolute constant $C$, and $A\smc B$ if $C$ may depend on the number $c$ in
\cref{thm:wide}. The symbols $O_c$ and $\Omega_c$ are used in the same way. It suffices to prove this theorem for small $c$, and we assume $0<c<1$.

Ranks do not change under small perturbations of $P$. We may therefore assume that the
$x$-coordinates of the points are distinct. Every plane through three points of $P$ has an equation
$z=\mathrm{const}+ex+uy$. We call $u$ the \emph{slope} of the plane, because it is the slope of the line in which
the plane meets a plane $x=x_0$. In such a plane \emph{right} means the direction of increasing $y$.
Triangles through a fixed pair have distinct slopes, since no four points are coplanar. This is the only distinction between slopes that we need in this section.

\subsection{Alternation}

Fix two points $p,q\in P$ and turn a plane about the line $pq$. For every $u$ there is one
plane through $p$ and $q$ with slope $u$. For another point $v\in P$ let $(0,A_v,B_v)$ be the vector from the line $pq$
to $v$ in the plane $x=x_v$. Then $v$ lies at height
\[
  B_v-uA_v
\]
above the plane of slope $u$. The plane $pqv$ is not vertical, so $A_v\ne0$, and its slope is $u_v=B_v/A_v$. Let
\[
  \kappa_{pq}(u)=\#\{v\in P:\ B_v<uA_v\}
\]
be the number of points strictly below the plane of slope $u$. It increases when the plane passes a
point with $A_v>0$, and it decreases when the plane passes a point with $A_v<0$.

\begin{lemma}[Alternation]\label{lem:alternation}
The function $\kappa_{pq}$ changes only at the slopes $u_v$. There it changes by $\sgn A_v$, and the
smaller of its two values is the rank of $pqv$. For every $j$, the signs $\sgn A_v$ of the triangles
$pqv$ of rank $j$ alternate when these triangles are ordered by slope.
\end{lemma}

\begin{proof}
At slope $u_v$ the plane contains $p$, $q$, $v$ and no other point of $P$. Just before and
just after, the count differs from the rank of $pqv$ only by $v$ itself. This proves the first two
claims. The triangles of rank $j$ are therefore the steps of $\kappa_{pq}$ between $j$ and $j+1$. After a step up
from $j$ to $j+1$, the next step between these values must go down.
\end{proof}

For halving triangles this is a known antipodality property, see \cite[Section~2(e) and Lemma~3.4]{SST01}. We use the lemma
in each of the next three sections.

\subsection{Segments pierce few targets}

A segment $ab$ \emph{pierces} a triangle if the open segment crosses the plane of the triangle at a point of the
triangle. For halving triangles, the following lemma is the three-dimensional version of a lemma of
Lov\'asz~\cite[Section~7]{BFL90}, \cite[Lemma~3.2]{SST01}.

\begin{lemma}[Piercing]\label{lem:piercing}
For any two points $a,b\in P$, the segment $ab$ pierces at most $n^2w$ targets.
\end{lemma}

\begin{proof}
No four points are coplanar, so the piercing points are interior to the triangles. We can thus move the line $ab$
slightly to a line $g$ in general position that still meets all triangles pierced by $ab$. Project the space along $g$
to a plane. The line $g$ becomes a point $o$, and we have to bound the number of projected targets that contain $o$.

Consider an edge $pq$, and for every other point $v$ let $\chi_v=\pm1$ indicate the side of the projected line $pq$ on which the
projection of $v$ lies. It is the sign of a linear form that vanishes on $q-p$ and on the direction of $g$. Modulo
$q-p$, the vector $v-p$ equals $(0,A_v,B_v)$. With suitable numbers $\alpha,\beta$,
\[
  \chi_v=\sgn(\alpha A_v+\beta B_v)=\sgn(A_v)\,\sgn(\alpha+\beta u_v).
\]
Take the triangles $pqv$ of one rank in the order of $u_v$. The first factor alternates by \cref{lem:alternation}, and
the second changes at most once. The sum of $\chi_v$ over these triangles is at most $2$ in absolute value, and over
the $w$ ranks of $I$
\[
  \Bigl|\sum_{v:\ \rank(pqv)\in I}\chi_v\Bigr|\le2w .
\]
Now move a point to $o$ along a generic segment that begins outside the convex hull of the projection of $P$. At the beginning it lies in no
projected target. When it crosses the projection of $pq$, it enters the targets $pqv$ on one side and leaves those on the other side.
The number of targets that contain it changes by the sum above, up to sign. Each of the at most $n^2/2$ edges is
crossed at most once, so at most $n^2w$ targets contain $o$.
\end{proof}

\subsection{The view from a point}\label{sec:view}

Fix $p\in P$. For every target $pab$ project the part of $ab$ in the half-space $x>x_p$ from $p$ to the plane
$x=x_p+1$. If $p$ comes before $a$ and $b$ in the $x$-order, the image is a segment. If $p$ is between them, it is a
ray. If $p$ is last, there is no image. The images form the \emph{link} of $p$. Its vertices are the images $\pi(q)$ of the
points $q$ with $x_q>x_p$, and the edge that comes from a target $pqv$ has the slope of this target.

Let $t_p$ be the number of targets with vertex $p$ and $r_p$ the number of rays in its link. Every target
gives a ray at just one vertex, the middle one in the $x$-order. Thus
\begin{equation}\label{eq:rays-triangles}
  \sum_pr_p=t,\qquad \sum_pt_p=3t .
\end{equation}

We count a pair of edges of the link that meet as one \emph{contact}, even if they meet at a common end.
Write $Y_p$ for the number of contacts. The same argument counts both kinds of contact.
Indeed, if the images of $ab$ and $cd$ meet, the ray from $p$ through their common point meets both
segments. Suppose that it meets $ab$ first, breaking ties arbitrarily. Then the point on $ab$ lies between
$p$ and the point on $cd$, possibly at the latter point. Thus the closed segment $ab$ meets the closed
target $pcd$. We charge the contact to $ab$.

A segment $ab$ meets at most $2n^2w$ targets. At most $n^2$ of them contain $a$ or $b$, and every other
one is pierced by $ab$, so \cref{lem:piercing} applies. Given $ab$ and the target $pcd$, there are at most
three choices for $p$, and each determines the pair of edges. For every set $E$ of input segments,
\begin{equation}\label{eq:contact-charge}
  \#\{\text{contacts in all links charged to a segment in }E\}\le 6n^2w\,|E| .
\end{equation}
In particular $\sum_pY_p\sm n^4w$.

\pagebreak[3]
\begin{lemma}[Rays force contacts]\label{lem:rays}
For every $p\in P$ we have $r_p\sm\sqrt{Y_p}+nw$.
\end{lemma}

\begin{proof}
Consider the edge from a target $pqv$ at the vertex $\pi(q)$, and let $A_v,B_v$ be defined by the line $pq$. If $x_v>x_p$, then $\pi(v)-\pi(q)$ is a positive multiple of $(0,A_v,B_v)$. If $x_v<x_p$, then the edge is the ray from $\pi(q)$ in the direction $(0,A_v,B_v)$. In both cases it leaves to the right exactly if $A_v>0$. By \cref{lem:alternation}, the edges of
one rank at $\pi(q)$ alternate between left and right in the order of slopes. We join every edge that arrives
from the left to the next edge of the same rank, which leaves to the right with a larger slope. In this way the link is
partitioned into convex paths that run from left to right. For each vertex and each rank at most two edges are not
joined at that vertex, so at most $2nw$ ends of paths are at vertices. A path with exactly one ray has its other end at a vertex. If $d$ paths are unbounded on both sides, then
\begin{equation}\label{eq:rays-paths}
  r_p\le2d+2nw .
\end{equation}

Each of the $d$ paths is the graph of a convex function on the whole axis. Its two rays are distinct
edges, and the slopes strictly increase at each join. Write $l(K)$ and $r(K)$ for the slopes of the
left and right rays of a path $K$. Choose $l(K)<s_K<r(K)$ different from every edge slope in the link.

Suppose that another path $A$ is disjoint from $K$ and lies above it. Comparing the rays near $-\infty$
and $+\infty$, respectively, we have
\[
  l(A)\le l(K)<s_K<r(K)\le r(A).
\]
Thus $A$ passes the slope $s_K$ at a join. At a given vertex and rank the joined pairs have disjoint
slope intervals, so at most one of them can witness such a passage. For fixed $K$ this gives at most
$nw$ choices of $A$.

Every other pair of paths meets, and a contact of two edges determines their two paths. Hence
\[
  \binom d2\le Y_p+nwd,\qquad d\sm\sqrt{Y_p}+nw .
\]
Now apply \cref{eq:rays-paths}.
\end{proof}

Summing over $p$ and using \cref{eq:rays-triangles} gives
\begin{equation}\label{eq:targets-contacts}
  t\sm\sum_p\sqrt{Y_p}+n^2w .
\end{equation}

\begin{corollary}[First bound]\label{cor:first}
For all $n\ge3$ and $w\ge1$ we have $f(n,w)\sm n^{5/2}\sqrt w$.
\end{corollary}

\begin{proof}
If $w>n$, use $f(n,w)\le n^3$. Otherwise \cref{eq:contact-charge,eq:targets-contacts} and Cauchy--Schwarz give
\[
  t\sm\Bigl(n\sum_pY_p\Bigr)^{1/2}+n^2w\sm n^{5/2}\sqrt w+n^2w\le2n^{5/2}\sqrt w .\qedhere
\]
\end{proof}

\subsection{A plane that meets many targets}

The \emph{span} of $ab$ is the difference of the positions of $a$ and $b$ in the $x$-order.
Few segments have small span. If $t\ge cT$, the other segments must account for many contacts,
and the triangles that give these contacts meet many sections.

\begin{lemma}[A rich section]\label{lem:section}
Let $t\ge cT$ and let $r$ be sufficiently large in terms of $c$. Then there is a plane $x=x_0$ that contains no point of $P$ and meets
$\Omega(c^3T)$ targets.
\end{lemma}

\begin{proof}
Choose one plane $x=\mathrm{const}$ in each of the $n-1$ gaps in the $x$-order, and let $E_*$ be the
largest number of targets met by one of these planes. Fix $0<\delta\le1$. Split $Y_p=Y'_p+Y''_p$
according as the charged segment has span less than $\delta n$ or at least $\delta n$.

There are at most $\delta n^2$ segments of the first kind. By \cref{eq:contact-charge},
\[
  \sum_p\sqrt{Y'_p}\le\Bigl(n\sum_pY'_p\Bigr)^{1/2}
  \sm\bigl(n\cdot n^2w\cdot\delta n^2\bigr)^{1/2}=\sqrt\delta\,T .
\]
Let $\mathcal L$ be the set of targets with an edge of the second kind. Each meets at least $\delta n$
of the planes, so $|\mathcal L|\le E_*/\delta$. If a contact in the link of $p$ is charged to such an
edge $ab$, then $pab\in\mathcal L$. Writing $\ell_p$ for the number of members of $\mathcal L$ at $p$,
we get $Y''_p\le\ell_p t_p$ and
\[
  \sum_p\sqrt{Y''_p}\le\Bigl(\sum_p\ell_p\Bigr)^{1/2}\Bigl(\sum_pt_p\Bigr)^{1/2}
  =3\sqrt{|\mathcal L|\,t}\le3\sqrt{tE_*/\delta}.
\]
Together with \cref{eq:targets-contacts} this gives
\[
  t\sm r^{-1/2}T+\sqrt\delta\,T+\sqrt{tE_*/\delta}.
\]
Take $\delta$ a sufficiently small constant times $c^2$. Since $t\ge cT$ and $r$ is large, the first
two terms account for at most half of $t$. Hence $E_*\gm\delta t\gm c^3T$.
\end{proof}

\section{Corners in the section}\label{sec:corners}

From now on we assume $t\ge cT$, and that $r$ is sufficiently large in terms of $c$ and of all other parameters that we choose. We
work in the plane of \cref{lem:section}. After a translation it is $\Pi=\{x=0\}$. Let $\pa$ be the set
of points of $P$ with $x>0$ and $\pb$ the set of points with $x<0$.

For the sweep we will need distinct slopes even for triangles that have no common edge. We can arrange
this by a small change of the heights, preserving all ranks and the sides of $\Pi$ on which the points lie. Indeed, a vertex of one
triangle that does not belong to another enters only the first slope. Its coefficient is nonzero since
the other two vertices have different $x$-coordinates.

\subsection{A graph in the plane}

For $a\in\pa$ and $b\in\pb$ let the \emph{site} $X_{ab}=(Y_{ab},Z_{ab})$ be the point where the segment $ab$ meets $\Pi$. Different pairs $ab$ give different sites, because no three points of $P$ are collinear and no four are coplanar. There are at most $N$
sites. A triangle that meets $\Pi$ has two vertices on one side and one vertex on the other, so its trace in $\Pi$ is a segment
between two sites that share a label. Let $\G$ be the graph on the sites whose edges are the traces of the targets. By
\cref{lem:section} it has $\Omega(c^3T)$ edges. The slope of an edge is the slope of its triangle, and the rank of an edge is the rank of its triangle.

\begin{lemma}\label{lem:generic}
After a small perturbation of $P$, no three sites are collinear, and no three traces of triangles have a common
interior point.
\end{lemma}

\begin{proof}
We remove the coincidences one at a time by small moves. A sufficiently small move does not create new collinear triples of sites. Regard three sites as three edges of a bipartite graph between
$\pa$ and $\pb$. If every point of $P$ that occurs belonged to at least two of the edges, then the three edges would form a triangle, which is impossible in a bipartite graph. So some point of $P$ belongs to only one of them. When this point moves, its site moves in all directions
and leaves the line through the two others.

Once no three sites are collinear, no site is an interior point of a trace, and two traces with a common end have no other common point. Hence a sufficiently small move does not create new triples of traces with a common interior point either. Indeed, before such a move the three closed traces would have a common point, and an end of one of them. This is a site, so it is an end of all three, and it remains their only common point.

Suppose that the traces of three triangles have a common interior point $z$. Two traces have different slopes, so any two of them determine
$z$. If one triangle has a vertex $v$ that is in neither of the others, then moving $v$ does not move $z$. The
opposite edge of this triangle misses $\Pi$ or meets it in an end of the trace, so it does not contain $z$. Therefore $v$ can leave the plane through $z$ and this edge.

If there is no such vertex, then every
vertex is in two or three of the triangles. Let $m_2$ and $m_3$ be the numbers of vertices of these two kinds. Then $2m_2+3m_3=9$, and since the triangles are different, $m_2=3$ and $m_3=1$. So the triangles are three faces of a tetrahedron with a common vertex. Their planes meet only
in this vertex, which is not in $\Pi$.
\end{proof}

We assume from now on that $P$ has these properties. For a fixed $b$ the sites $X_{a'b}$, $a'\in\pa$, form a \emph{column}, and for a fixed $a$ the sites
$X_{ab'}$, $b'\in\pb$, form a \emph{row}. An edge of $\G$ joins two sites of a column or two sites of a row. We say that it changes $a$
or that it changes $b$, respectively.

\paragraph{The sweep.}
Consider a site $X_{ab}$ and increase the slope $u$ from $-\infty$ to $\infty$. Every other point $v\in P$ gives one \emph{event} at $X_{ab}$, at the slope of the triangle
$abv$. Let $\kappa_{ab}$ be the function of \cref{lem:alternation}. If $v\in\pa$, the trace of $abv$ goes from $X_{ab}$ to $X_{vb}$, and the vector $X_{vb}-X_{ab}$ is a positive multiple of $(A_v,B_v)$, because the distance from the line $ab$ grows linearly along $bv$. So the edge goes to the right exactly if
$A_v>0$. The same holds for $v\in\pb$. The lemma says that
\[
  \kappa_{ab}\text{ increases by one if the edge goes to the right, and decreases by one if it goes to the left,}
\]
and that the smaller of the two values is the rank of the edge. In particular, the ranks of consecutive events at a site differ by at most one.
For a rank $j\in I$ let the \emph{list} $(X_{ab},j)$ consist of the edges of $\G$ of rank $j$ at $X_{ab}$ in the order of slopes. All triangles $abv$ of rank $j$ are in it, and
its edges alternate between left and right.

\begin{definition}
A \emph{corner} consists of two consecutive edges of a list, the first of which changes $a$ and the second of which changes $b$. The
common site is its \emph{pivot} and the two edges are its \emph{legs}. Let $e_\G$ be the number of corners.
\end{definition}

An edge is a leg of at most two corners, one for each of its ends. Different corners with the same pivot have different first legs and
different second legs. Finally, each of the at most $Nw=M$ lists contains at most one corner whose legs lie on different sides of a given slope. Hence for every slope $u$
\begin{equation}\label{eq:split-corners}
  \#\{\text{corners with one leg of slope less than }u\text{ and one of slope greater than }u\}\le M .
\end{equation}

\paragraph{Positions.}
We order the sites $X_{a'b}$ of a column by the values $Z_{a'b}-uY_{a'b}$, that is, by their height above a line of slope $u$. The sites $X_{ab'}$ of a row are ordered in the same way. The \emph{position} of a site in its column or row at the slope $u$ is the number of
sites that come before it.

This order has a meaning in space. The planes of slope $u$ through $b$ and the points $a'\in\pa$ all contain the line through $b$ with direction $(0,1,u)$. They are therefore ordered
in the same way everywhere in the half-space $x\ge0$. So the position of $X_{ab}$ in its column is the number of points of $\pa$ below the plane of slope $u$ through $a$ and $b$. In the same way, its position in
its row is the number of points of $\pb$ below this plane. Together,
\[
  \kappa_{ab}(u)=(\text{position of }X_{ab}\text{ in its column})+(\text{position of }X_{ab}\text{ in its row}).
\]
An event at which an edge changes $a$
exchanges two neighbors in a column, and it does not affect the order of a row. For an edge that changes $b$ the roles are exchanged.

Suppose that a column exchange has rank $q$. Just before it, the site moving from column position $i$
to $i+1$ has level $\kappa=q$, and the site moving from $i+1$ to $i$ has level $q+1$. Thus the two sites
have the \emph{same row position} $q-i$, and this position does not change at the exchange. The analogous
statement holds with rows and columns interchanged.

The next lemma says that the two positions determine the site.

\begin{lemma}[Positions]\label{lem:positions}
Let $u$ be different from the slopes of all triangles, and let $0\le i<|\pa|$ and $0\le j<|\pb|$. Exactly one site has position $i$ in its column and
position $j$ in its row at the slope $u$. In particular, at most $n$ sites have a given value of $\kappa_{ab}(u)$.
\end{lemma}

\begin{proof}
We look for a plane $z=h+ex+uy$ that contains a point of $\pa$ and a point of $\pb$ and has $i$ points of $\pa$ and $j$ points of $\pb$ strictly below it. For
$e\in\R$ let $\varphi(e)$ be the $(i+1)$-st smallest of the numbers
\[
  z_a-uy_a-ex_a\qquad(a\in\pa),
\]
and let $\psi(e)$ be the $(j+1)$-st smallest of the corresponding numbers for $\pb$. Since $x_a>0$ on $\pa$ and $x_b<0$ on $\pb$, the function $\varphi$ is
continuous and strictly decreasing from $\infty$ to $-\infty$, and $\psi$ is continuous and strictly increasing from $-\infty$ to $\infty$. So there is exactly one $e$ with
$\varphi(e)=\psi(e)$. Let $h$ be the common value.

The plane with these parameters contains a point of $\pa$ and a point of $\pb$. It contains no third point of $P$, because $u$ is not the slope of a triangle. So it determines one
site, and this site has the positions $i$ and $j$. Conversely, the plane of slope $u$ through a site with these positions satisfies $h=\varphi(e)=\psi(e)$, and is the same plane.

If $\kappa_{ab}(u)=i+j$ is given, then $i$ determines $j$. There are at most $n$ choices for $i$.
\end{proof}

\subsection{Convex and concave paths}

Alternating lists have appeared in links and in the section. The following lemma contains what we need about them. It will be applied to
several graphs.
The use of convex chains goes back to Dey~\cite{Dey98}.

\pagebreak[3]
\begin{lemma}[Alternating lists]\label{lem:lists}
Let $G$ be a simple graph with $v$ vertices and $E$ edges, drawn in the plane with straight edges, such that no edge is vertical and no three vertices are collinear. Suppose that the edges at each vertex are
divided into lists, in each of which edges to the left and edges to the right alternate in the order of slopes. Let $B$ be the
number of lists. Then $G$ can be partitioned into at most $B$ convex paths and also into at most $B$ concave paths. A set of edges that meets
$B_1$ of the convex and $B_2$ of the concave paths has at most $B_1B_2$ pairs of crossing edges. Moreover
\[
  E\sm v+(vB)^{2/3}.
\]
\end{lemma}

\begin{proof}
In each list we join every edge that arrives from the left to the next edge, which leaves to the right with a larger slope. This gives convex paths. A path
starts with an edge to the right that is not joined, and only the first edge of a list can be of this kind. For concave paths we reverse the order of
slopes.

Let two edges cross, and let $K$ be the convex path of the one with smaller slope and $K'$ the concave path of the other one. The height of
$K$ minus the height of $K'$ is a convex function, and it changes from positive to negative at the crossing. A convex function does this at most once. So $K$ and $K'$ determine the crossing, and with it the
two edges.

There are thus at most $B^2$ pairs of crossing edges, and after a small perturbation of the drawing at most $B^2$ crossings. The crossing lemma \cite[Theorem~1]{Sze97}, \cite[Theorem~1]{Tot25} says that a graph with $E\ge4v$ edges has
$\Omega(E^3/v^2)$ crossings. Hence $E\le4v$ or $E^3\sm v^2B^2$.
\end{proof}

For $\G$ itself there are at most $M$ lists. It has at most $M$ convex paths, at most $M$ concave paths, and at most
$M^2$ crossings.

\subsection{There are many corners}

\begin{proposition}\label{prop:many-corners}
There is $\sigma>0$ that depends only on $c$ such that $\G$ has at least $\sigma T$ corners.
\end{proposition}

\Cref{lem:lists} for the whole graph $\G$ is not sufficient. Consider the edges that change $a$. They are divided among the columns, and we can draw each column separately. Cut every list
into its runs of edges that change $a$. Each run except the last one in its list is followed by an edge that changes $b$, and this gives a corner. Let $R_b$ be the number of runs in the column of $b$. Then $\sum_bR_b\le M+e_\G$,
and each column has at most $n$ sites. By \cref{lem:lists} and H\"older's inequality the number of edges is, up to a constant factor and smaller terms, at most
\[
  \sum_b(nR_b)^{2/3}\le n\Bigl(\sum_bR_b\Bigr)^{2/3}\le n\,(M+e_\G)^{2/3}.
\]
If this is of order $T$, then $e_\G\gm(T/n)^{3/2}=r^{-1/4}T$, since $M=r^{-1/2}T$ is smaller. We have lost a factor $r^{1/4}$, because a drawing of a whole column has $n$
vertices although at any moment an edge only joins two neighbors in the column.

We want drawings with far fewer than $n$ sites. Dividing the column positions into blocks would
separate the ends of an edge whenever they exchange across a block boundary. Instead, for a fixed
column we divide the \emph{row positions} into blocks. The two ends then stay together. To bound the
number of sites in a block we also restrict their levels, using the identity $i=\kappa-j$.

\begin{lemma}\label{lem:edges-corners}
For every integer $1\le D\le r$, the number $E$ of edges of $\G$ satisfies
\[
  \frac ET\sm D^{-1/6}+D^{1/6}\Bigl(\frac{e_\G}T\Bigr)^{2/3} .
\]
\end{lemma}

\begin{proof}[Proof of \cref{prop:many-corners}]
We have $E/T\gm c^3$. Choose $D$ as a large constant times $c^{-18}$. Then the first term in \cref{lem:edges-corners} accounts for at most half of $E/T$,
and the second term gives $e_\G/T\gm(c^3D^{-1/6})^{3/2}\gm c^9$.
\end{proof}

\paragraph{A belt of levels.}
Write $I=\{l,\dots,l+w-1\}$. Between successive events we know the level $\kappa$ of every site.
We include the two intervals before the first and after the last event. We count a triangle meeting
$\Pi$ as one event, affecting its two sites. If we keep levels from $l$ through $l+w$, the ends of
every edge of $\G$ are present immediately before and after its event. A little extra room on either
side allows us to limit the number of entries and exits.

\begin{lemma}[A belt of levels]\label{lem:belt}
For every integer $w\le H\le n$ we can choose an integer $0\le U<H$ such that, if we retain the sites with
\[
  l-U\le\kappa\le l+w+U,
\]
then at most $3nH$ sites are retained at any time between events, and the set of retained sites changes
at only $O(n^{5/2}/\sqrt H)$ events. No edge of $\G$ changes this set.
\end{lemma}

\begin{proof}
There are at most $3H$ levels in the belt. The positions are constant in each gap between events,
so we can apply \cref{lem:positions} at a slope in the gap avoiding the slopes of all triangles.
At an event of rank $q$ the two levels exchanged are $q$ and $q+1$. Thus a change requires
$q=l-U-1$ or $q=l+w+U$. Such a rank is outside $I$, at distance at most $H$ from it, and determines
$U$. By \cref{cor:first} there are $O(n^{5/2}\sqrt H)$ events in this enlarged band. Averaging over
the $H$ choices of $U$ gives the result.
\end{proof}

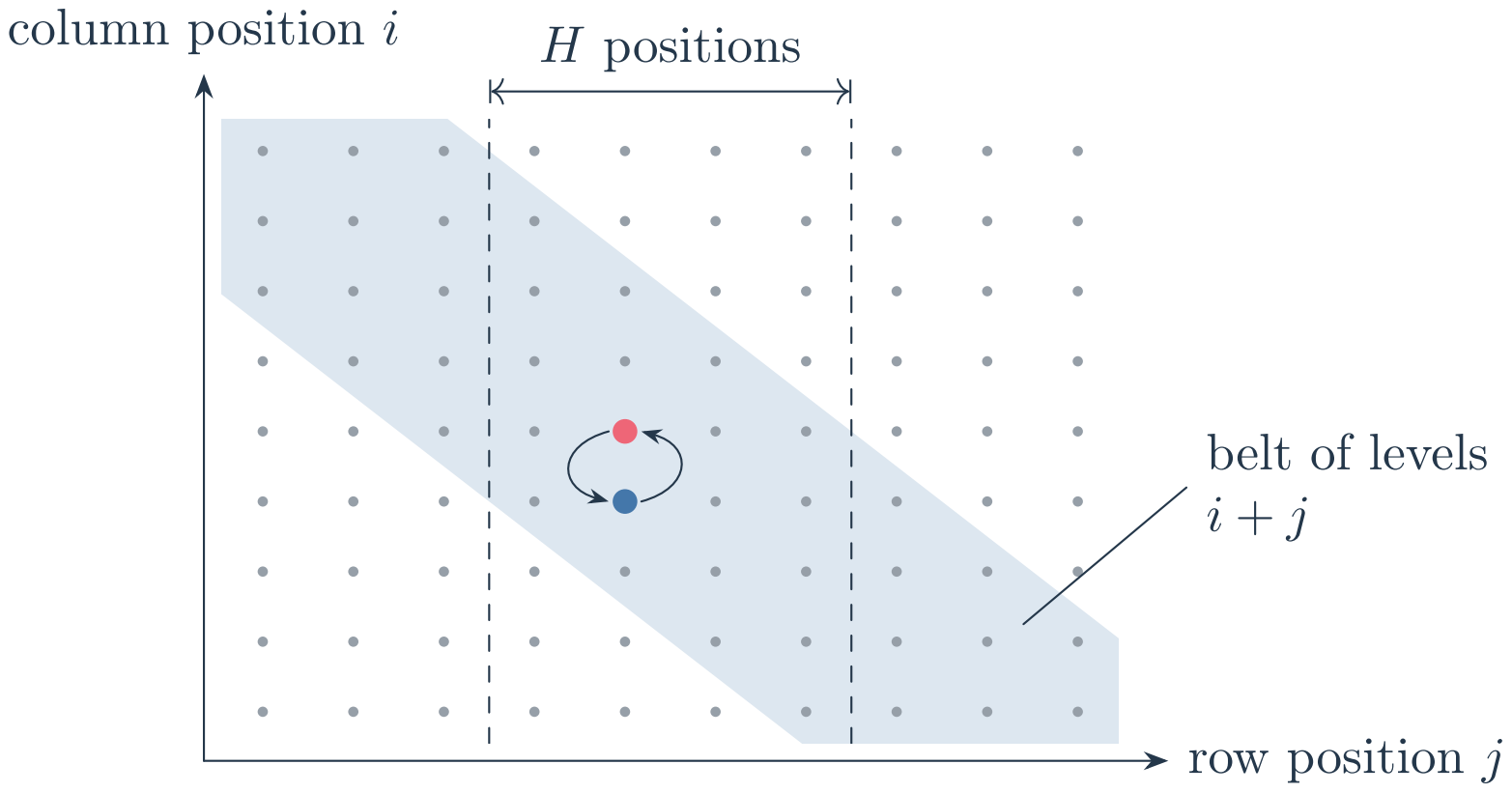
\begin{figure}[t]
\centering
\begin{tikzpicture}[font=\small,line cap=round,line join=round,x=.62cm,y=.48cm]
  \begin{scope}
    \clip (-.45,-.45) rectangle (9.45,8.45);
    \fill[tolbluetint] (-4,9.5)--(10,-4.5)--(10,.5)--(-4,14.5)--cycle;
    \foreach \j in {0,...,9} \foreach \i in {0,...,8}
      \fill[ink!48] (\j,\i) circle (1pt);
    \foreach \j in {2.5,6.5} \draw[ink,dashed] (\j,-.45)--(\j,8.45);
  \end{scope}
  \draw[ink,-{Stealth}] (-.65,-.7)--(10,-.7) node[right] {row position $j$};
  \draw[ink,-{Stealth}] (-.65,-.7)--(-.65,9.1) node[above] {column position $i$};
  \draw[ink,|<->|] (2.5,8.85)--(6.5,8.85) node[midway,above] {$H$ positions};
  \fill[tolblue] (4,3) circle (2.4pt);
  \fill[tolred] (4,4) circle (2.4pt);
  \draw[ink,-{Stealth[length=4pt]}] (4.18,3) .. controls (4.75,3.2) and (4.75,3.8) .. (4.18,4);
  \draw[ink,-{Stealth[length=4pt]}] (3.82,4) .. controls (3.25,3.8) and (3.25,3.2) .. (3.82,3);
  \draw[ink,thin] (8.4,1.25)--(10.2,3.2) node[right,align=left] {belt of levels\\$i+j$};
\end{tikzpicture}
\caption{Grouping the sites of one column. Each lattice point is a possible pair of positions $(j,i)$.
The shaded belt restricts $i+j$ and the dashed lines delimit a block of row positions $j$.
The two sites of a column edge exchange the indicated positions. Neither leaves the group.}
\label{fig:blocks}
\end{figure}

\begin{proof}[Proof of \cref{lem:edges-corners}]
We first count edges that change $a$. Put $H=Dw$ and use the belt of \cref{lem:belt}. Divide the
row positions $j$ into blocks of $H$ consecutive integers with a common shift. Group retained sites
by their column $b$ and the block of $j$ (\cref{fig:blocks}). Each group has $O(H)$ sites at any one
time: $i=\kappa-j$ ranges over $O(H)$ positions, all distinct within the column. At an edge that
changes $a$, both ends stay in one group since they keep their common row position.

\paragraph{Changes of group.}
Besides entries into and exits from the belt, a site can change groups only by a unit step of $j$
across a block boundary while retained. The rank of the event is then within $H$ of $I$, and just one
of the $H$ shifts puts the boundary at this step. As in \cref{lem:belt}, we can fix the shift so that
the total number of entries and exits, summed over all groups, is
\[
  O(n^{5/2}/\sqrt H)=O(\sqrt D\,T/H).
\]
A move between groups counts once at each group.

\paragraph{Cutting the sweep.}
For each group separately, cut the sweep just after every $H$-th event that changes its membership.
Place the cuts between events. In each piece draw the edges that change $a$ in this group during the
piece. These drawings partition the edges under consideration.

Let $v_d$ count the intervals for which individual sites are present in the group during piece $d$,
counting a site anew each time it returns. There are $O(H)$ sites at the start and at most $2H$ entries,
so $v_d=O(H)$. There are $O(N/H)$ groups and $O(\sqrt D\,T/H^2)$ cuts in all. Since $H\le n$ gives
$NH\le\sqrt D\,T$, we have
\begin{equation}\label{eq:group-sums}
  \sum_d v_d\sm N+\frac{\sqrt D\,T}{H}\sm\frac{\sqrt D\,T}{H},
  \qquad \sum_d v_d^2\sm\sqrt D\,T .
\end{equation}

\paragraph{The lists in a drawing.}
Restrict a site's list at one rank to an interval of presence, excluding the events of entry and exit.
Every edge in this portion that changes $a$ belongs to the drawing, and every incidence in the drawing
occurs this way. Each run of such edges is an alternating list. Except possibly for the last, each run
is followed by an edge that changes $b$, giving a corner. Its pivot and first leg determine the group,
piece and interval, so no charge repeats. For the resulting numbers $B_d$ of lists,
\[
  \sum_d B_d\le w\sum_d v_d+e_\G\sm T/\sqrt D+e_\G .
\]
For row edges group sites by column position. Charge each run except possibly the first to the corner
with the preceding edge. Here the pivot and second leg determine the charge.

In either case drawing $d$ has at most $v_d$ sites. By \cref{lem:lists} the total number of edges of
this kind is $O(\sum_d v_d+\sum_d(v_d B_d)^{2/3})$. The first sum is $O(T/\sqrt D)$. For the second,
H\"older's inequality and \cref{eq:group-sums} give
\begin{align*}
  \sum_d(v_d B_d)^{2/3}
   &\le\Bigl(\sum_d v_d^2\Bigr)^{1/3}\Bigl(\sum_d B_d\Bigr)^{2/3}
     \sm(\sqrt D\,T)^{1/3}\Bigl(\frac T{\sqrt D}+e_\G\Bigr)^{2/3}\\*
   &\sm D^{-1/6}T+D^{1/6}T\Bigl(\frac{e_\G}T\Bigr)^{2/3}.\qedhere
\end{align*}
\end{proof}

\section{Two estimates}\label{sec:estimates}

This section contains the two inequalities behind the computation in \cref{eq:overview-gain}. The first bounds a family of corners by the
number of its sites and crossings. The second bounds the number of sites with an edge in a short interval of slopes.

\subsection{Few sites and few crossings allow few corners}

We say that a family of corners \emph{uses} the pivots and the other ends of its legs.

\pagebreak[3]
\begin{proposition}[Corner inequality]\label{prop:corner-inequality}
Let a family of $e$ corners use $v$ sites, and let $X$ be the number of pairs of its legs that cross. Then
\[
  e\sm v^{3/4}X^{1/4}+v .
\]
\end{proposition}

For the family of all corners, $v\le N$ and $X\le M^2$, and the first term is at most $N^{3/4}M^{1/2}=T$. The second term is small.
Since $N=(nw)^{-1/2}\,T\le r^{-1/2}T$, we can write the inequality as
\begin{equation}\label{eq:corner-normalized}
  \frac eT\sm\Bigl(\frac vN\Bigr)^{3/4}\Bigl(\frac X{M^2}\Bigr)^{1/4}+r^{-1/2}\,\frac vN .
\end{equation}

To prove the proposition, let $W=X_{ab}$ be the pivot of the corners $(U_1,V_1),\dots,(U_q,V_q)$, where $U_i$ is in the column of $W$ and $V_i$ is in its row. The $U_i$ are
distinct, and so are the $V_i$. Every path $U_iWV_j$ consists of two legs of the family. It joins two sites
$X_{a'b}$ and $X_{ab'}$. Conversely, if these two ends are given, then the pivot is $X_{ab}$ or $X_{a'b'}$. So a pair of ends belongs to at most two pivots, and we are free to choose which $U_i$ is joined to which $V_j$.

We use this freedom after a random selection of sites. Let every site be selected with probability $p$. If we insist on the original corners, then the two ends of
only $p^2q$ corners at $W$ are selected on average. If we first select and then join, we have about $pq$ ends of either kind and obtain about $pq$ paths. It is best to choose
$p$ as small as possible, and this works as long as $pq$ is not small for an average site, that is, for $p$ of order $v/e$.

\begin{lemma}[Pairing after selection]\label{lem:recombine}
Let a family of $e$ corners use $v$ sites, and let $X$ be the number of pairs of its legs that cross. Suppose that $e\ge32v$, and select each of the $v$ sites
independently with probability $p=16v/e$. There is a simple graph on the selected sites and a drawing of it that has, in expectation,
\[
  pv\text{ vertices},\qquad\Omega(pe)\text{ edges}\qquad\text{and at most}\qquad4p^2X\text{ crossings}.
\]
\end{lemma}

\begin{figure}[t]
\centering
\begin{tikzpicture}[x=.92cm,y=.92cm,font=\small,line cap=round,line join=round]
\foreach \dx in {0,8} {
 \begin{scope}[shift={(\dx,0)}]
  \fill[ink!5] (0,0) circle[radius=1.08];
  \draw[ink!45,dashed] (0,0) circle[radius=1.08];
  \foreach \a/\r/\col in {12/2.60/tolblue,53/2.22/tolblue,121/2.22/tolred,165/2.8/tolred,
                            213/2.65/tolblue,257/2.1/tolred,323/2.45/tolblue} {
    \ifnum\dx=0
      \draw[\col,very thick] (0,0)--(\a:\r);
    \else
      \ifnum\a=12
        \draw[ink!68,densely dashed] (\a:1.08)--(\a:\r);
      \else
        \draw[\col,very thick] (\a:1.08)--(\a:\r);
      \fi
    \fi
    \ifnum\a=121
        \fill[tolred] (\a:\r) ++(-.107,-.107) rectangle ++(.214,.214);
    \else\ifnum\a=165
        \fill[tolred] (\a:\r) ++(-.107,-.107) rectangle ++(.214,.214);
    \else\ifnum\a=257
        \fill[tolred] (\a:\r) ++(-.107,-.107) rectangle ++(.214,.214);
    \else
        \fill[tolblue] (\a:\r) circle (3.05pt);
    \fi\fi\fi
  }
  \ifnum\dx=0
    \draw[ink,fill=white,thick] (0,0) circle (3.15pt);
    \node[ink] at (0,-2.72) {Four column and three row neighbors};
  \else
    \draw[ink,very thick] (53:1.08)--(121:1.08) (165:1.08)--(213:1.08) (257:1.08)--(323:1.08);
    \node[ink] at (0,-2.72) {Three edges after pairing};
  \fi
 \end{scope}
}
\draw[-{Stealth},ink!70,semithick] (3.15,0)--(4.85,0);
\end{tikzpicture}
\caption{The pivot (open circle) is not selected. The selected ends in its column are drawn as circles and those in its row as squares. Inside a small disk we join
two ends of different kinds that are neighbors in the circular order, remove them, and repeat this. The dashed leg is left over.}
\label{fig:pairing}
\end{figure}
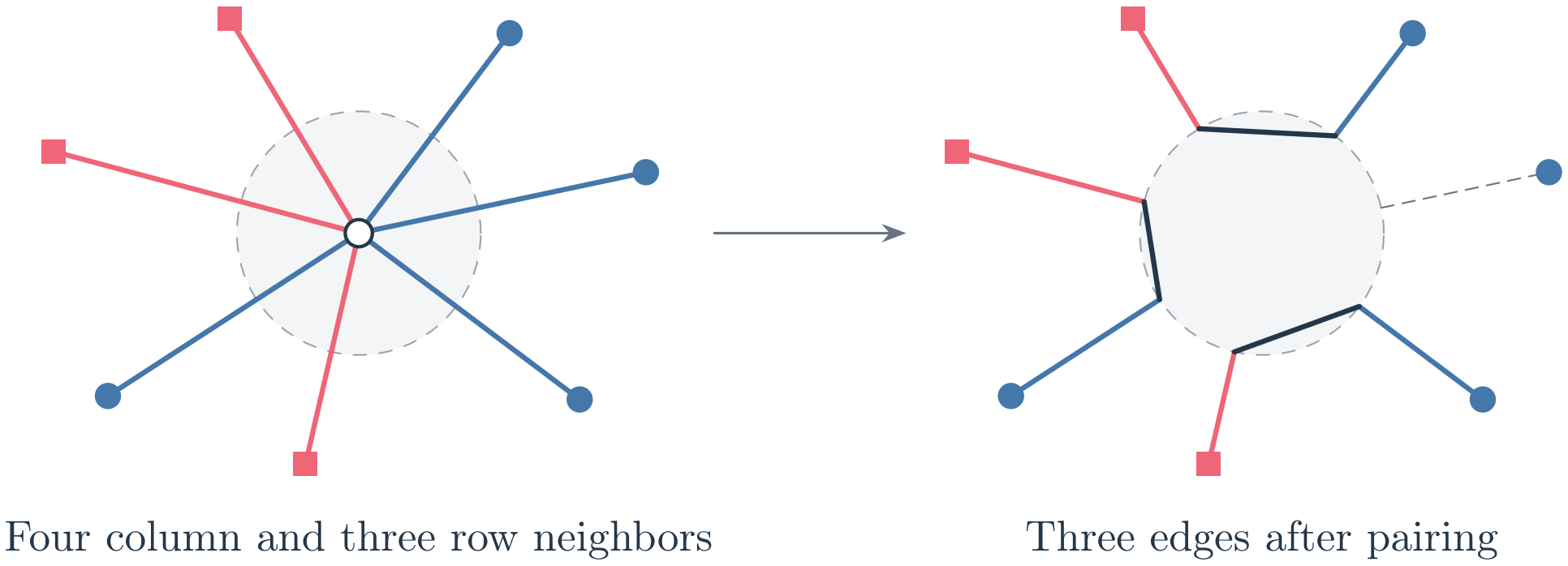

\begin{proof}
At every pivot that is not selected, we pair as many selected ends in its column with selected ends in its row as possible. For a pivot of $q$ corners the numbers
$q_1$ and $q_2$ of selected ends of the two kinds are independent and binomially distributed with mean $pq$. Since $\E[(q_1-q_2)^2]=2pq(1-p)$,
\[
  \E\min(q_1,q_2)=pq-\tfrac12\,\E|q_1-q_2|\ge pq-\sqrt{pq/2}.
\]
This is at least $pq/2$ if $pq\ge8$. The pivots with $pq<8$ have together at most $8v/p=e/2$ corners. A pivot is not selected with probability at least $\frac12$,
independently of the ends. So the expected number of pairs is $\Omega(pe)$.

Each pair gives a path of two legs. As we have seen, two ends belong to at most two pivots, and at a given pivot they are paired at most once. We keep one path for each pair of ends, and still have
$\Omega(pe)$ paths in expectation. They are the edges of the graph.

A leg is used by at most one path, because only the end that is not selected can be the pivot, and there each selected end is paired at most once. By \cref{lem:generic} no site is an interior point of a leg, so a small disk around the pivot meets only the legs at this pivot. In this disk the paths leave the legs and pass from one leg to the
other along chords. If we choose the pairs as in \cref{fig:pairing}, the chords do not cross. Indeed, as long as there are ends of both kinds, two neighbors in the circular order are of
different kinds, and their chord has all remaining ends on one side.

Every crossing in the drawing is therefore a crossing of two legs of the family. These have four different ends, and at least one end of each leg must be selected. This has probability
at most $(2p)^2$.
\end{proof}

\begin{proof}[Proof of \cref{prop:corner-inequality}]
Let $K\ge32$ be a large absolute constant. If $e<Kv$, there is nothing to prove. Otherwise we take the graph of \cref{lem:recombine}. The crossing lemma \cite[Theorem~1]{Sze97}, \cite[Theorem~1]{Tot25} says that a simple
graph with $v'$ vertices and $X'$ crossings has $O(v'+(v'^2X')^{1/3})$ edges. We take expectations and use H\"older's inequality for the product of $v'^{2/3}$ and $X'^{1/3}$:
\[
  pe\sm pv+\bigl((pv)^2\cdot p^2X\bigr)^{1/3}.
\]
Since $v\le e/K$, the first term on the right is at most half of the left side after multiplication by the implicit constant. Hence
\[
  e^3\sm p\,v^2X,\qquad\text{and with }p=\frac{16v}e\text{ we get}\qquad e^4\sm v^3X .\qedhere
\]
\end{proof}

\subsection{Few sites are active in a short interval of slopes}

A \emph{window} is a set of edges of $\G$ that is consecutive in the order of slopes. A site is \emph{active} in a window $J$ if it has an edge in $J$, and $a_J$ is
the number of active sites. Active sites bound the number of crossings in a window. Indeed, the edges of $J$ at each site form at most $w$ alternating lists, and
\cref{lem:lists} gives
\begin{equation}\label{eq:window-paths}
  J\text{ has a partition into at most }wa_J\text{ convex paths, and one into at most }wa_J\text{ concave paths.}
\end{equation}
In particular, $J$ has at most $w^2a_J^2$ crossings.

If we divide all edges into $m$ windows, then $\sum_Ja_J\le mN$, and every site could be active in every window. The following bound is better. For
\cref{sec:strips} we need an exponent below $1/2$.

\begin{proposition}[Active sites]\label{prop:active}
Let $1\le m\le r$. For any $m$ disjoint windows, $\sum_Ja_J\sm m^{1/3}N$.
\end{proposition}

\begin{proof}
Use \cref{lem:belt} with $H=\lceil nm^{-2/3}\rceil$, which lies between $w$ and $n$ since $m\le n/w$.
For each nonempty window take a slope interval starting just before its first edge and ending just
after its last. We can make these intervals disjoint. Every active site is retained at the start of
its interval or enters the belt during the interval, since it is retained when its edge occurs.
There are at most $3nH$ sites at each start and at most two entries at each change. Thus
\[
  \sum_J a_J\sm mnH+\frac{n^{5/2}}{\sqrt H}\sm m^{1/3}N .\qedhere
\]
\end{proof}

\section{Coordinates in which corners are spread out}\label{sec:charts}

By \cref{prop:many-corners} the section has at least $\sigma T$ corners. We will give the plane
three different pairs of coordinates in which the \emph{same} family of $\Omega_c(T)$ corners is
spread out. The point of using three pairs will be that we can recognize a square in the original
plane by comparing distances in the three coordinate systems.

\subsection{Windows with few internal crossings}

Let $m$ be a large integer that depends only on $c$. We divide the edges into at most $m$ windows such that each has few active sites.

\begin{lemma}\label{lem:windows}
If $r$ is large in terms of $m$, then the edges of $\G$ can be divided into at most $m$ windows with $a_J\sm m^{-2/3}N$ for each window $J$. There are $O(m^{-1/3}M^2)$ crossings between edges of the
same window.
\end{lemma}

\begin{proof}
Use the belt of \cref{lem:belt} with $H=\lceil nm^{-2/3}\rceil$ as in the proof of \cref{prop:active}.
Let $B$ be the number of events at which the set of retained sites changes. Set
$q=1+\lfloor B/m\rfloor$ and cut the sweep just after every $q$-th such event. Since $mq>B$, there
are fewer than $m$ cuts, even if the last change is followed by more edges. Omit the pieces with no
edges of $\G$. In each remaining piece every active site is present at the start or enters at one of
at most $q$ changes. Hence
\[
  a_J\le 3nH+2q\sm nH+1+\frac{n^{5/2}}{m\sqrt H}\sm m^{-2/3}N .
\]
By \cref{eq:window-paths} and \cref{prop:active}, the number of crossings inside the windows is at most
\[
  w^2\sum_Ja_J^2\le w^2\,\max_Ja_J\,\sum_Ja_J\sm w^2\cdot m^{-2/3}N\cdot m^{1/3}N=m^{-1/3}M^2.\qedhere
\]
\end{proof}

We fix this division. Windows are ordered by slope, and $A<B$ means that the slopes in $A$ are smaller than those in $B$. We choose disjoint closed intervals $[\alpha_J,\beta_J]$ that contain the slopes of $J$ in their interiors. We say that a path which is the graph of a function on the whole axis \emph{has slopes in} an interval if all its chords
do. The basic observation is the following. If $A<B$, then
\begin{equation}\label{eq:meet-once}
  \text{a path with slopes in }[\alpha_A,\beta_A]\text{ and one with slopes in }[\alpha_B,\beta_B]\text{ meet exactly once,}
\end{equation}
because the difference of the two functions is strictly monotone with a rate at least $\alpha_B-\beta_A$.

\subsection{Height ranks}\label{sec:height-ranks}

The construction and the proofs in this subsection follow \cite[Sections~3.1 and~3.2]{OA26}.

By \cref{eq:window-paths} the window $J$ has a partition into at most $M$ convex paths. We extend each of them by two rays to a convex path over the whole axis, with slopes in $[\alpha_J,\beta_J]$. Then we add lines with such
slopes until there are exactly $M$ paths, given by convex functions $g_{J,1},\dots,g_{J,M}$. We choose the rays and lines so that they avoid all crossings of $\G$. We want to measure the position of a point by
the proportion of these paths that lie below it. We need a continuous version of this proportion.

Let $\Phi:\R\to(0,1)$ be continuous and strictly increasing with limits $0$ and $1$ and with $\Phi(0)=\frac12$. For a small number $\delta_J>0$, the \emph{height rank} of a point is
\[
  R_J(Y,Z)=\frac1M\sum_{i=1}^M\Phi\Bigl(\frac{Z-g_{J,i}(Y)}{\delta_J}\Bigr).
\]
Consider a crossing of an edge of $J$ with an edge of another window. By \cref{lem:generic} only one of the $M$ paths passes through it. If it is the $i$-th path from below, then $MR_J\to i-\frac12$ for
$\delta_J\to0$. There are finitely many crossings, so we can fix $\delta_J$ with
\begin{equation}\label{eq:rank-at-crossing}
  \Bigl|R_J-\frac iM\Bigr|\le\frac1M\qquad\text{at all these crossings.}
\end{equation}

The function $R_J$ is strictly increasing in $Z$ with limits $0$ and $1$. Moving to the right along a line of slope larger than $\beta_J$ increases the difference $Z-g_{J,i}(Y)$ for every $i$, and it
increases $R_J$. A slope smaller than $\alpha_J$ decreases $R_J$. In short,
\begin{equation}\label{eq:rank-monotone}
  R_J\text{ increases to the right along slopes}>\beta_J\text{ and decreases along slopes}<\alpha_J .
\end{equation}
On a level curve $R_J$ does not change, so no chord of it has a slope larger than $\beta_J$ or smaller than $\alpha_J$. Therefore every level curve of $R_J$ is a path with slopes in $[\alpha_J,\beta_J]$.

\begin{lemma}[Charts]\label{lem:charts}
Let $A<B$. The map $(R_A,R_B)$ is a homeomorphism of $\Pi$ onto $(0,1)^2$. If a window $J$ comes before both or after both, then $R_J$ is monotone in each of the two coordinates, everywhere in the same sense.
\end{lemma}

\begin{proof}
A level curve of $R_A$ and a level curve of $R_B$ meet exactly once, by \cref{eq:meet-once}. The map is thus a continuous bijection onto $(0,1)^2$, and it is a homeomorphism by invariance of domain. Now move to the right
along a level curve of $R_A$. Its slopes are in $[\alpha_A,\beta_A]$, so by \cref{eq:rank-monotone} the ranks of all later windows decrease and those of all earlier windows increase. In particular $R_B$ decreases, and it parametrizes the curve. So, for fixed $R_A$, the rank $R_J$ is an increasing function of $R_B$ if $J$ comes after both windows, and a decreasing one if $J$ comes before both.

To the right along a level curve of $R_B$ the rank $R_A$ increases. For fixed $R_B$, the rank $R_J$ is therefore a decreasing function of $R_A$ if $J$ comes after both windows, and an increasing one if $J$ comes before both.
\end{proof}

We call $(R_A,R_B)$ a \emph{chart}. The next two lemmas say that a chart spreads out the crossings of $A$ and $B$, and that edges have bounded length in it. We measure distances in charts in the maximum norm.

\pagebreak[3]
\begin{lemma}\label{lem:square-crossings}
Let $h\ge1/M$. A square of side $h$ in the chart $(R_A,R_B)$ contains $O(h^2M^2)$ crossings of an edge of $A$ with an edge of $B$.
\end{lemma}

\begin{proof}
To each crossing we assign the pair $(i,j)$ such that the $i$-th path of $A$ from below and the $j$-th path of $B$ from below pass through it. For fixed $i$, the $i$-th lowest of the functions $g_{A,1},\dots,g_{A,M}$ at each position defines again a
path with slopes in $[\alpha_A,\beta_A]$, because on an interval of length $t$ each of the functions grows by an amount between $\alpha_At$ and $\beta_At$, and so does the $i$-th lowest value. By \cref{eq:meet-once}, different crossings have different pairs. By \cref{eq:rank-at-crossing}, there are $O(Mh)$ possible values of $i$ and of $j$ for the crossings in a square of side $h$.
\end{proof}

\pagebreak[3]
\begin{lemma}\label{lem:variation}
For every window $J$, the total variation of $R_J$ along all edges of $\G$ is at most $2M$. In every chart, the images of all edges have total length at most $4M$.
\end{lemma}

\begin{proof}
The graph $\G$ has a partition into at most $M$ concave paths. Along a concave path, the difference between its height and $g_{J,i}$ is a concave function. So each summand of $MR_J$ first rises and then falls between $0$ and $1$, and its variation is at most $2$. Hence $R_J$ has variation at most $2$ along
the path. The length of a curve is at most the sum of the variations of its coordinates.
\end{proof}

\subsection{Keeping both legs in one square}

For each window $J$ put a grid of intervals of length $h$ on the $R_J$-axis. Here $h$ is a power of
$1/2$, and we can shift each grid separately. These intervals give a square grid in every chart. We call
a corner \emph{local} if its two legs are in one window and, for every $J$, the values of $R_J$ along
both legs lie strictly inside a single interval. We call the tuple of these intervals the \emph{address}
of the corner. The important observation is that
\begin{equation}\label{eq:address}
  \text{two local corners with crossing legs have the same address.}
\end{equation}
Indeed, the point of intersection determines every interval in the tuple.

\begin{lemma}\label{lem:local-corners}
The shifts can be chosen so that no site or crossing is on a grid line in any chart, and all but
$O(mM/h)$ corners are local.
\end{lemma}

\begin{proof}
By \cref{eq:split-corners}, at most $mM$ corners have legs in different windows. Choose the shifts
independently and uniformly in $[0,h)$. Almost surely no site or crossing is on a grid line. The
probability that the values of $R_J$ on an edge meet an interval boundary is at most the variation
of $R_J$ along that edge divided by $h$. Each edge is a leg of at most two corners. Thus by
\cref{lem:variation} the expected number of corners cut by the grids is at most
\[
  \frac2h\sum_J\sum_{\text{edges}}\bigl(\text{variation of }R_J\bigr)\le\frac{4mM}h .\qedhere
\]
\end{proof}

\subsection{Comparing the charts}

A square with many corners in one chart might have a very large image in another chart. We will
avoid squares where any of the relevant changes of coordinates grows too fast. The estimate we need
uses only monotonicity. We first give its one-dimensional version.

\begin{lemma}\label{lem:monotone-line}
Let $\varphi:\R\to[0,1]$ be nondecreasing and $\lambda>0$. If finitely many intervals $(a_i,b_i)$ satisfy $\varphi(b_i)-\varphi(a_i)>\lambda(b_i-a_i)$, then their union has length at most $2/\lambda$.
\end{lemma}

\begin{proof}
Take a minimal subfamily with the same union and order it by left ends. Any two of its intervals that are not neighbors are disjoint, so it consists of two families of disjoint intervals. In each family the increments of $\varphi$ sum to at most $1$.
\end{proof}

\begin{lemma}\label{lem:monotone-plane}
Let $g:(0,1)^2\to[0,1]$ be monotone in each variable, with the sense in each variable independent
of the other. Let $0<h\le1$ and $\Lambda>0$. All but $O(\Lambda^{-1}h^{-2})$ squares $Q$ of a grid of side $h$ have the property that
\[
  |g(x)-g(y)|\le\Lambda\max\{h,|x-y|\}\qquad\text{for all }x\in Q\cap(0,1)^2,\ y\in(0,1)^2 .
\]
\end{lemma}

\begin{proof}
After reflections, $g$ is nondecreasing in both variables. We extend it to $\R^2$ by the supremum of $g$ over all points of $(0,1)^2$ that are at most $x$ in both coordinates, with the value $0$ if there are none. The extension is nondecreasing with values in $[0,1]$. Let $Q$ be a square without the property, and let $x$ and $y$ violate the inequality. Put $\tau=\max\{h,|x-y|\}$ and $\mathbf 1=(1,1)$. For every $z\in Q$ we have $|z-x|\le\tau$ and $|z-y|\le2\tau$. So $x$ and $y$ lie between $z-2\tau\mathbf 1$ and $z+2\tau\mathbf 1$ in each coordinate, and by monotonicity
\[
  g(z+2\tau\mathbf 1)-g(z-2\tau\mathbf 1)\ge|g(x)-g(y)|>\Lambda\tau .
\]
The function $t\mapsto g(z+t\mathbf 1)$ thus increases on the interval $|t|<2\tau$ at an average rate larger than $\Lambda/4$, and this interval covers the intersection of the diagonal line through $z$ with $Q$. By \cref{lem:monotone-line}, the squares without the property cover a length of at most
$8/\Lambda$ on every diagonal line. We integrate over all diagonal lines that meet them. Their total area is $O(1/\Lambda)$.
\end{proof}

\subsection{Six windows}

Fix shifts as in \cref{lem:local-corners}. For a pair $i<j$ of windows let $A=(R_i,R_j)$. We will
exclude two kinds of squares of its grid. Put $K=m^3$ and $\Lambda_0=m^4$. Call a square \emph{bad} if
\begin{itemize}
  \item it contains the images under $A$ of the pivots of more than $Kh^2T$ local corners, counted
  with multiplicity, or
  \item it is exceptional in \cref{lem:monotone-plane} with $\Lambda=\Lambda_0$ for some
  $g=R_k\circ A^{-1}$ with $k<i$ or $k>j$.
\end{itemize}
These functions are monotone by \cref{lem:charts}. There are $O(T)$ corners by
\cref{prop:corner-inequality}, so the number of bad squares in each chart is
\[
  O\left(\frac{1}{Kh^2}+\frac{m}{\Lambda_0 h^2}\right)=O(m^{-3}h^{-2}).
\]
Count each crossing of edges of different windows $i,j$ in the chart of \emph{that pair} only.
For $r$ sufficiently large we have $h\ge1/M$. By \cref{lem:square-crossings}, the number of these
crossings in bad squares, summed over the charts, is
\begin{equation}\label{eq:bad-crossings}
  O\bigl(m^2\cdot m^{-3}h^{-2}\cdot h^2M^2\bigr)=O(M^2/m).
\end{equation}

For an address, a pair $i<j$ is \emph{available} if the corresponding square in its chart is not bad.
Two pairs $i<j$ and $i'<j'$ are \emph{separated} if $j<i'$ or $j'<i$.

\begin{lemma}[Groups]\label{lem:groups}
Let $\A$ be a set of pairs $i<j$ of windows, no three of which are pairwise separated. The windows can be divided into at most five groups such that no pair of $\A$ has both
windows in one group.
\end{lemma}

\begin{proof}
If $\A$ is empty, one group suffices. Otherwise let $j_1$ be the smallest $j$ for which some pair $i<j$ is in $\A$, and let $j_2$ be the smallest $j$ for which some pair with
$j_1<i<j$ is in $\A$. If $j_2$ exists, we take the groups
\[
  J<j_1,\qquad J=j_1,\qquad j_1<J<j_2,\qquad J=j_2,\qquad J>j_2 .
\]
The choice of $j_1$ and $j_2$ excludes a pair of $\A$ inside the first or the third group. A pair inside the last group would be separated from the two pairs that define $j_1$ and $j_2$, and
these are separated from each other. If $j_2$ does not exist, the groups $J<j_1$, $J=j_1$ and $J>j_1$ have the property.
\end{proof}

\begin{proposition}[Six windows]\label{prop:six-windows}
We can fix $m$ and $\delta>0$ in terms of $c$ alone with the following property. For any dyadic $0<h\le1$ and $r$ sufficiently large in terms of $c$ and $h$,
there are six windows
\[
  F_1<F_2<G_1<G_2<H_1<H_2
\]
and at least $\delta T$ local corners for which the three displayed pairs are all available.
\end{proposition}

\begin{proof}
Call a local corner unsuccessful if its address admits no three pairwise separated available pairs.
Apply \cref{lem:groups} to the available pairs at each unsuccessful address, numbering the groups
from left to right. Assign each unsuccessful corner to one of five families by the group number of
the window of its legs. The groups of windows may differ from address to address.

Consider a crossing of two legs within one family. By \cref{eq:address} the corners have the same
address, so they use the same division into groups. If their windows are different, the pair is
unavailable since both windows lie in one group. The crossing therefore lies in a bad square of the
chart of this pair. The remaining crossings are internal to windows.

By \cref{eq:bad-crossings,lem:windows} each family has $O((m^{-1}+m^{-1/3})M^2)$ crossing pairs
of legs. Apply \cref{eq:corner-normalized} once to each family with $v\le N$. Altogether there are
\[
  O\bigl(m^{-1/12}+r^{-1/2}\bigr)T
\]
unsuccessful corners. Fix $m$ so large in terms of $\sigma$ that for large $r$ this is at most
$\sigma T/4$. At most $\sigma T/4$ corners are not local by \cref{lem:local-corners}, since
$M/T=r^{-1/2}$ and $r$ is chosen after $h$. For each of at least $\sigma T/2$ corners choose three
separated available pairs. There are at most $m^6$ choices, giving the assertion with
$\delta=\sigma/(2m^6)$.
\end{proof}

\section{From rank squares to affine squares}\label{sec:geometry}

The three charts in \cref{prop:six-windows} are
\[
  F=(R_{F_1},R_{F_2}),\qquad G=(R_{G_1},R_{G_2}),\qquad H=(R_{H_1},R_{H_2}).
\]
We use $F$ to count corners and sites, and $G,H$ to control the shape of the image of an affine
square. Our aim is a grid of $s^2$ affine squares of which a positive proportion each contain
many corners on few sites.

In this section constants may depend on $c$ but not on $s$. The order of choices is $c$, then a large
integer $s$, then $b$ and $\rho_0$, then a small dyadic $h$, and finally large $r$. In particular,
$m,K,\Lambda_0,\delta$ are fixed before $s$. The actual windows and charts are obtained only after
these choices.

\paragraph{What availability gives.}
Retain the corners of \cref{prop:six-windows}. Put mass $1/T$ at $F(p)$ for each retained corner
with pivot $p$, and denote the resulting measure by $\nu$. By \cref{prop:six-windows} and the first condition on bad squares,
\begin{equation}\label{eq:corner-mass}
  \nu((0,1)^2)\ge\delta,\qquad \nu(D)\le K|D|
\end{equation}
for each grid square $D$ of side $h$ in $F$, where $|D|$ denotes its area. The upper bound holds also
on unions of such squares. We use half-open squares throughout the rank grid.

The second condition applies in both directions, since the pairs defining the charts are separated.
For each retained pivot $p$, every $y\in\Pi$ and $E\in\{G,H\}$ it gives
\begin{align}
  |E(p)-E(y)|&\le\Lambda_0\max\{h,|F(p)-F(y)|\},\label{eq:compare-by-F}\\
  |F(p)-F(y)|&\le\Lambda_0\max\{h,|E(p)-E(y)|\}.\label{eq:compare-by-E}
\end{align}

\subsection{Affine coordinates and directions}

We choose affine coordinates in $\Pi$ that are adapted to the three charts. Take three vectors that point to the right in $\Pi$. Their slopes $\tau_1,\tau_2,\tau_3$ lie strictly between the intervals of the windows,
\[
  \beta_{F_2}<\tau_1<\alpha_{G_1},\qquad\beta_{G_2}<\tau_2<\alpha_{H_1},\qquad\beta_{H_2}<\tau_3 .
\]
Since $\tau_1<\tau_2<\tau_3$, the second vector is a positive combination of the two others, and after a scaling of these it is their sum. We can thus choose the coordinates such that the three vectors have the directions
\[
  \rightarrow\ \text{(right)},\qquad\nearrow\ \text{(diagonal)},\qquad\uparrow\ \text{(up)} .
\]
By \cref{eq:rank-monotone}, a move in one of these directions changes both coordinates of a chart in the same sense:
\begin{equation}\label{eq:signs}
\begin{array}{c|ccc}
   &\text{right}&\text{diagonal}&\text{up}\\ \hline
 F&+&+&+\\
 G&-&+&+\\
 H&-&-&+
\end{array}
\end{equation}

Next we divide the edges of $\G$ by their directions in the new coordinates. We divide the directions into $O(s)$ intervals of angle at most $1/s$, and also divide at the direction that was vertical in $\Pi$. Choose the other cuts off the finitely many edge directions. The edges with directions in one interval form an \emph{angular window}. When the original slope increases from $-\infty$ to $\infty$, the
direction in the new coordinates turns monotonically by a half-turn. Hence angular windows are windows in the sense of \cref{sec:estimates}, and all edges of one angular window, oriented to the right in the original picture, have directions in one cone of angle at most $1/s$. Since $r$ is large in terms of $s$, there are at most $r$ angular windows, and by \cref{prop:active}
\begin{equation}\label{eq:angular-active}
  \sum_Ja_J\sm s^{1/3}N,
\end{equation}
where $J$ ranges over the angular windows. We divide each angular window into convex and into concave paths as in \cref{eq:window-paths}. From here on, a \emph{path} is one of these. It runs from left to right in the original picture and starts at a site.

\subsection{A square with many corners on few sites}

Every site active in $J$ starts at most $w$ convex and at most $w$ concave paths of $J$: in each
of the two constructions in \cref{lem:lists}, only the first edge of a list in the chosen order can
start a path. Thus to count starts in a region it suffices to count active sites there.

For a region $D$ in the chart $F$ put
\begin{equation}\label{eq:mass}
  \mu(D)=\frac{\#\{\text{sites in }D\}}N+
  \frac{\text{length of edges in }D}M+
  s^{-1/3}\sum_J\frac{\#\{\text{sites in }D\text{ active in }J\}}N .
\end{equation}
We count the length inside $D$ of the $F$-images of \emph{all} edges of $\G$, and the images of
all sites. Both measures are zero outside $(0,1)^2$. By \cref{lem:variation,eq:angular-active},
$\mu((0,1)^2)\sm1$.

We group the shifted $h$-squares of $F$ into squares of side $2h$, then $4h$, and so on, using the
same grid origin. We call the $b^2$ equal subsquares of such a square its \emph{tiles} when $b$ is
a power of two and the tiles have side at least $h$.

\begin{lemma}\label{lem:good-region}
Let $b\ge2$ be a power of two, $\rho_0$ a sufficiently small power of $1/2$ in terms of $c$, and $h$
sufficiently small in terms of $c,b,\rho_0$. There is a grid square $S$ with closure in $(0,1)^2$ and
side $bh\le\rho\le\rho_0$ such that every tile $D$ of $S$ satisfies
\[
  \nu(D)\gmc |D|,\qquad \mu(D)\smc |D| .
\]
\end{lemma}

\begin{proof}
Let $\omega=\nu-\beta\mu$, with $\beta>0$ so small that $\beta\mu((0,1)^2)\le\delta/8$.
Among the squares of side $\rho_0$ meeting the unit square, those whose closures are not inside
$(0,1)^2$ have total area $O(\rho_0)$. By \cref{eq:corner-mass} they cost $O(K\rho_0)\le\delta/8$
in $\nu$ if $\rho_0$ is small enough. The other squares therefore have total $\omega$ at least
$3\delta/4$ and total area at most one. Start with one of density at least $d=\delta/2$.

If the current density is $\eta\ge d$ and one tile has density below $d/2$, the other tiles have
average density at least
\[
  \frac{b^2\eta-d/2}{b^2-1}\ge\eta+\frac d{2b^2} .
\]
Pass to a tile of highest density and repeat. By \cref{eq:corner-mass} the density is at most $K$,
so we stop after at most $2Kb^2/d$ replacements. We take $h$ small enough beforehand that even
the last tiles have side at least $h$. In the final square $S$ every tile satisfies
\[
  \nu(D)\ge\omega(D)\ge\tfrac d2|D|,\qquad
  \beta\mu(D)=\nu(D)-\omega(D)\le K|D| .\qedhere
\]
\end{proof}

Choose $b$ as the smallest power of two at least $C_1s$, with $C_1$ a sufficiently large constant
depending only on $c$, and take $\rho_0\le s^{-1/3}$. Fix $S$ as in \cref{lem:good-region} and write
$\ell=\rho/b$ for the tile side. In particular $\mu(S)\smc\rho^2$. Each tile contains the image of a
retained pivot, so the comparison of the charts extends to the whole square.

\begin{lemma}\label{lem:comparison}
For some $\Lambda\ge1$ depending only on $c$, for $F(x),F(y)\in S$ and $E\in\{G,H\}$,
\[
  |E(x)-E(y)|\le\Lambda\bigl(|F(x)-F(y)|+\ell\bigr),\qquad
  |F(x)-F(y)|\le\Lambda\bigl(|E(x)-E(y)|+\ell\bigr).
\]
\end{lemma}

\begin{proof}
Choose a retained pivot $p$ with $F(p)$ in the tile of $F(x)$. Then $|F(x)-F(p)|\le\ell$ and
$|E(x)-E(p)|\le\Lambda_0\ell$ by \cref{eq:compare-by-F}, since $h\le\ell$. Apply
\cref{eq:compare-by-F,eq:compare-by-E} to $p,y$ and use the triangle inequality. We may take
$\Lambda=1+\Lambda_0^2$.
\end{proof}

\subsection{How many affine squares contain a tile?}

Take the point whose $F$-image is the center of $S$. Grow a closed axis-parallel square about it
until the image first reaches distance $\rho/4$ from this center. Such a size exists by continuity
and surjectivity of $F$. By translation and uniform scaling make the square $U=[0,1]^2$. Thus
\begin{equation}\label{eq:unit-square}
  F(U)\subset S,\qquad \dist(F(U),\partial S)\ge\rho/4,\qquad \diam F(U)\ge\rho/4 .
\end{equation}
Divide $U$ into $s^2$ closed squares of side $1/s$. For each such square $Q$, put
\[
  d_Q=\diam F(Q),\qquad m_Q=\#\{\text{tiles }D\text{ of }S:F^{-1}(D)\subset\inter Q\} .
\]
We only need one tile per square. The key is that a square with a large image must contain the
preimages of many tiles. Thus a few such squares cannot account for the entire distance across the rows.

\paragraph{The order on opposite sides.}
Let $a,a'$ be the lower left and upper right vertices of an axis-parallel square $Q\subseteq U$,
possibly $U$ itself. By \cref{eq:signs}, $d_Q=|F(a')-F(a)|$. Let $z$ be any point of its diagonal
$aa'$, and let $y_b,y_t,y_l,y_r$ be arbitrary points on the bottom, top, left and right sides.
The same signs give, in both coordinates (see \cref{fig:diagonal}),
\begin{align}
  G(y_b)&\le G(a)\le G(z)\le G(a')\le G(y_t),\label{eq:vertical-order}\\
  H(y_r)&\le H(a')\le H(z)\le H(a)\le H(y_l).\label{eq:horizontal-order}
\end{align}
In particular $|H(y_l)-H(y_r)|\ge|H(a)-H(a')|$. Applying \cref{lem:comparison} twice gives
\[
  |F(y_l)-F(y_r)|\ge d_Q/\Lambda^2-2\ell .
\]
Apply this to $U$, with $y_l,y_r$ the ends of a horizontal segment across the middle of any row
of the grid. By \cref{eq:unit-square} its image has diameter $\gmc\rho$ for $C_1$ large enough.
Summing the triangle inequality over the $s$ rows gives
\begin{equation}\label{eq:row-sum}
  \sum_Q d_Q\gmc s\rho .
\end{equation}

\begin{lemma}\label{lem:tile-count}
Each square $Q$ of the grid satisfies $d_Q\smc\ell(1+\sqrt{m_Q})$.
\end{lemma}

\begin{proof}
Suppose $d_Q>32\Lambda^2\ell$, since otherwise there is nothing to show. By continuity choose $z$
on $aa'$ with $|F(z)-F(a)|=d_Q/2$. Then $|F(z)-F(a')|\ge d_Q/2$ as well.

Consider $y\notin\inter Q$ with $F(y)\in S$. If $y$ is southwest of $a$ or northeast of $a'$, the
monotonicity of $F$ gives $|F(z)-F(y)|\ge d_Q/2$. Here and below the quadrants include their
boundaries. For the other points the orders in \cref{eq:vertical-order,eq:horizontal-order} extend
beyond the sides. Indeed, southeast of $a$ we have $G(y)\le G(a)$, and northwest of $a$ we have
$H(y)\ge H(a)$. Northwest of $a'$ we have $G(y)\ge G(a')$, and southeast of $a'$ we have
$H(y)\le H(a')$. These four quadrants cover the remaining points. In each case, for $E=G$ or $H$ and
$a_*=a$ or $a'$, we have $|E(z)-E(y)|\ge|E(z)-E(a_*)|$. By \cref{lem:comparison},
\[
  |F(z)-F(y)|\ge \frac{d_Q}{2\Lambda^2}-2\ell>\frac{d_Q}{4\Lambda^2} .
\]
Thus every tile contained in the square of radius $d_Q/(4\Lambda^2)$ about $F(z)$ counts towards
$m_Q$. This neighborhood lies in $S$ by \cref{eq:unit-square}, since
$d_Q\le\rho/2$. Its radius is greater than $8\ell$, so it contains $\Omega_c((d_Q/\ell)^2)$ whole
tiles, as required.
\end{proof}

\pagebreak[3]
\begin{proposition}\label{prop:grid-corners}
There is a family of $\Omega_c(\rho^2T)$ local corners such that the legs of each corner lie in the interior of one square $Q$ of the grid, and the corners in each $Q$ use $O_c(\rho^2N/s^2)$ sites.
\end{proposition}

\begin{proof}
Let $g$ be the number of grid squares with $m_Q>0$. As their interiors are disjoint,
$\sum_Qm_Q\le b^2$. By \cref{eq:row-sum,lem:tile-count} and Cauchy--Schwarz,
\[
  s\rho\smc\sum_Qd_Q\smc\ell\Bigl(s^2+\sum_Q\sqrt{m_Q}\Bigr)
  \le\rho\Bigl(\frac{s^2}b+\sqrt g\Bigr).
\]
The implicit constants are independent of $C_1$. Since $b\ge C_1s$, we may absorb the first term
for $C_1$ sufficiently large, obtaining $g\gmc s^2$.

For each of these $g$ squares take just one tile $D$ counted by $m_Q$. Take all retained corners
whose pivots map into $D$. Both legs map into the same $h$-square as the pivot by locality, hence
into $D$, so they lie in $\inter Q$. By \cref{lem:good-region} the tile gives $\Omega_c(\ell^2T)$
corners using $O_c(\ell^2N)$ sites. Since $C_1s\le b<2C_1s$, summing over the selected squares proves
the proposition.
\end{proof}

\section{Strips and the proof of \texorpdfstring{\cref{thm:wide}}{the theorem on wide bands}}\label{sec:strips}

We divide the corners of \cref{prop:grid-corners} into strips. We use the coordinates of $\Pi$ in which the grid divides the unit square, see \cref{fig:strips}. For an angular window $J$ let $\nu_J$ be a unit vector orthogonal to the middle direction of $J$, and consider the strips
\[
  \{z\in\Pi:\ k\le s\langle\nu_J,z\rangle<k+1\},\qquad k\in\mathbb Z,
\]
of width $1/s$. A corner in a square $Q$ of the grid is assigned to $i=(J,k)$ if both legs are in $J$ and the center of $Q$ lies in the $k$-th strip of $J$. By \cref{eq:split-corners}, only $O(sM)$ corners have legs in different angular windows. If $e_i$ is the number of corners assigned to $i$, then
\begin{equation}\label{eq:strip-total}
  \sum_ie_i\ge\gamma\rho^2T-O\bigl(s\,r^{-1/2}\bigr)T
\end{equation}
with a constant $\gamma>0$ that depends only on $c$.

Let the corners of $i$ use $x_iN$ sites, and let $y_iM$ be the number of convex and concave paths of $J$ that contain one of their legs.

\pagebreak[3]
\begin{lemma}\label{lem:strip-counts}
We have
\[
  \max_ix_i\smc\frac{\rho^2}s,\qquad\sum_ix_i\smc s^{1/3}\rho^2,\qquad\sum_iy_i\smc\rho .
\]
\end{lemma}

\begin{proof}
The squares of the grid with centers in one strip lie in a strip of width $O(1/s)$. The unit square contains $O(s)$ of them, and the corners in each use $O_c(\rho^2N/s^2)$ sites. This proves the first bound.

A site that is used by some corners lies in the interior of only one square of the grid. It is counted for at most one strip of each angular window $J$, and only if it is active in $J$. Its image is in $S$. By \cref{eq:mass} and \cref{lem:good-region},
\[
  \sum_ix_i\le s^{1/3}\mu(S)\smc s^{1/3}\rho^2 .
\]

For the third bound we first show that a path $K$ of $J$ is counted for at most four strips. Let $p$ and $p'$ be points on legs of $K$ that we count, with $p$ before $p'$. The vector $p'-p$ is a sum of vectors in a cone of angle at most $1/s$ around the middle direction of $J$, so it lies in this cone. Its length is at most $\sqrt2$, and
\[
  |\langle\nu_J,p'-p\rangle|\le\sqrt2\,\sin\frac1{2s}<\frac1s .
\]
The centers of the squares that contain $p$ and $p'$ differ by less than $3/s$ in the direction $\nu_J$. This holds for any two legs of $K$ that we count, so the centers of the squares that contain these legs lie in at most four strips.

It remains to count the paths that contain a leg of one of our corners. Every site active in $J$
starts at most $2w$ paths of $J$ in the two partitions together. Thus by \cref{eq:mass} the number
of paths starting in $S$ is at most
\[
  2w\,s^{1/3}N\mu(S)\smc s^{1/3}\rho^2M\le\rho M,
\]
since $\rho\le\rho_0\le s^{-1/3}$.

Any other such path starts outside $S$ and reaches a point of $F([0,1]^2)$, which has distance at least $\rho/4$ from the boundary of $S$ by \cref{eq:unit-square}. It has length at least $\rho/4$ in $S$. Every edge belongs to one convex and one concave path, and the edges have total length at most $M\mu(S)\smc\rho^2M$ in $S$. So there are $O_c(\rho M)$ such paths. Together,
\[
  \sum_iy_iM\le4\cdot\#\{\text{paths that contain a leg of one of our corners}\}\smc\rho M .\qedhere
\]
\end{proof}

\begin{proof}[Proof of \cref{thm:wide}]
Suppose that the theorem fails for some $c$, where $0<c<1$. Then for arbitrarily large $r$ there are a point set and a band with $t\ge cT$, and all results of \cref{sec:links,sec:corners,sec:estimates,sec:charts,sec:geometry} apply. By \cref{lem:lists}, the legs of the corners of $i$ have at most $y_i^2M^2$ crossings. The corner inequality \cref{eq:corner-normalized} gives
\[
  \frac{e_i}T\sm x_i^{3/4}y_i^{1/2}+r^{-1/2}x_i .
\]
We sum over $i$ and use the Cauchy--Schwarz inequality and \cref{lem:strip-counts}:
\begin{align*}
  \sum_ix_i^{3/4}y_i^{1/2}
  &\le\bigl(\max_ix_i\bigr)^{1/4}\Bigl(\sum_ix_i\Bigr)^{1/2}\Bigl(\sum_iy_i\Bigr)^{1/2}\\
  &\smc\Bigl(\frac{\rho^2}s\Bigr)^{1/4}\bigl(s^{1/3}\rho^2\bigr)^{1/2}\rho^{1/2}
  =s^{-1/12}\rho^2 .
\end{align*}
Together with \cref{eq:strip-total} we obtain
\[
  \gamma\rho^2\smc s^{-1/12}\rho^2+r^{-1/2}s^{1/3}\rho^2+s\,r^{-1/2}.
\]
We divide by $\rho^2$ and use $\rho\ge h$. There is a constant $C'$ that depends only on $c$ with
\[
  \gamma\le C'\Bigl(s^{-1/12}+s^{1/3}r^{-1/2}+s\,h^{-2}r^{-1/2}\Bigr).
\]
Neither $\gamma$ nor $C'$ depends on $s$. We choose $s$ so large that the first term contributes at most $\gamma/4$. Then we fix $b$, $\rho_0$ and $h$. For large $r$ the two other terms contribute at most $\gamma/4$ each, which is a contradiction.
\end{proof}

\section{Growth of a band of ranks}\label{sec:sampling}

We now turn the constant factor in \cref{thm:wide} into a power. We compare two bands with the
same center on the \emph{same point set}. Enlarging the width by a fixed factor $L$ will increase the
count by a factor of at least $2\sqrt L$. Iteration gives the power, and the depth of the band tells us when to stop.

\subsection{Two bands on one point set}

Let $P$ consist of $n\ge3$ points in general position. We count each triangle in both orientations.
The rank $q(\tau)$ of an oriented triangle $\tau$ is the number of points strictly on its negative side.
For a band $I$ of $b$ consecutive integers let $t^\pm(I)$ count the oriented triangles of rank in $I$.
The band may include integers that are not feasible ranks. For an integer $d\ge0$ write
\[
  I^{+d}=\{q\in\mathbb Z:\dist(q,I)\le d\} .
\]
For odd $L\ge1$ write $LI=I^{+(L-1)b/2}$, the band of $Lb$ integers with the same center as $I$.

\begin{proposition}[Growth of a band]\label{prop:expansion}
There is an absolute odd integer $L>1$ such that for every $P$ and every band $I$ of $b\ge1$ ranks
with $Lb\le n$,
\[
  t^\pm(LI)\ge 2\sqrt L\,t^\pm(I).
\]
\end{proposition}

The proof uses the following local estimate. Its two counts concern $P$, but the factor relating them
only involves the extremal function for sets of $36w$ points.

\begin{proposition}[Local sampling]\label{prop:local-sampling}
For integers $1\le b\le w\le n$ and every band $I$ of $b$ ranks,
\[
  t^\pm(I)\sm \frac{f(36w,b)}{w^3}\,t^\pm(I^{+36w}).
\]
\end{proposition}

\begin{proof}[Proof of \cref{prop:expansion}]
Take $w=Ab$ for a large integer $A$, and put $L=72A+1$. Then $I^{+36w}=LI$, and $w\le n$ whenever
$Lb\le n$. By \cref{thm:wide}, uniformly in $b$,
\[
  \frac{f(36Ab,b)}{(Ab)^3}
  =\frac{36^{5/2}}{\sqrt A}\cdot\frac{f(36Ab,b)}{(36Ab)^{5/2}\sqrt b}
  =o(A^{-1/2})\qquad(A\to\infty).
\]
The implicit constant in \cref{prop:local-sampling} is absolute. Since $L\le73A$, we can therefore
fix $A$ so that $t^\pm(I)\le t^\pm(LI)/(2\sqrt L)$.
\end{proof}

\subsection{The cells of a sample}

Call an oriented triangle of rank in $I$ a \emph{target}. We will place each target in a simplex of a
random subdivision of the space of oriented planes. We need a bound on the number of input planes
meeting the simplex of a \emph{fixed target}, rather than a bound valid simultaneously for all simplices.

For $n=3$, \cref{prop:local-sampling} is immediate since $w\le3$, $f(36w,b)\ge1$ and
$I\subset I^{+36w}$. Assume $n\ge4$.
We represent the point $p_i$ by the linear form
\[
  \ell_i(u,t)=\langle u,p_i\rangle+t\qquad\text{on }\R^4 .
\]
A vector $(u,t)$ with $u\ne0$, up to positive multiples, is an oriented plane, and the forms that are negative there are the points on its negative side. For $u=0$ all forms have the same sign. Three points of $P$ are not collinear, so their forms vanish on a line, and $u\ne0$ on this line except at the origin. Its two rays are the
two orientations of the triangle. Since no four points are coplanar, any four forms are linearly independent.

Choose four of the points uniformly at random. We call them \emph{permanent}, and they belong to every sample. Their forms divide $\R^4$ into sixteen orthants. In each of these we normalize the sum of the absolute values of the four forms to
$1$. The four absolute values are then barycentric coordinates, and the orthant becomes a tetrahedron. All other forms are affine functions on it, and we call their zero sets the \emph{planes} of the points. For a set $R$ of points that contains the
permanent ones, the planes of $R$ divide the tetrahedra into cells. Every vertex of a cell lies on the planes of three points of $R$ and of no other point of $P$, so it is an oriented triangle.

We write $\mathcal T(R)$ for the canonical triangulation of these cells \cite[Section~5.1]{CF90}. In each tetrahedron fix a linear functional that depends only on the permanent points and has different values at all oriented triangles with vertices in $P$. A vertex is \emph{lower} than another if its value is smaller. A simplex $v_0v_1v_2v_3$ of $\mathcal T(R)$ arises from three choices:
\begin{itemize}
  \item a cell $G_0$, with lowest vertex $v_0$,
  \item a facet $G_1$ of $G_0$ that does not contain $v_0$, with lowest vertex $v_1$,
  \item an edge $G_2=v_2v_3$ of $G_1$ that does not contain $v_1$, where $v_2$ is lower than $v_3$.
\end{itemize}
We take the simplices to be closed. In each cell they cover the cell and have disjoint interiors:
we cone first the nonincident edges to the lowest vertex of each facet, then the resulting triangles
on the nonincident facets to the lowest vertex of the cell.

Only three forms vanish at a vertex. Their signs give at most eight incident cells, even for a vertex
on the boundary of a permanent tetrahedron. In each cell the vertex is on three facets, and on two
edges of each of these facets. The cell, the facet and the edge determine the simplex, and hence
\begin{equation}\label{eq:charge-vertices}
  \text{each oriented triangle is the vertex }v_2\text{ of at most }48\text{ simplices of }\mathcal T(R).
\end{equation}

For a simplex $\Delta$ that can occur in this way, let $D(\Delta)$ be the set of points whose planes contain a vertex of $\Delta$, and let $k(\Delta)$ be the number of points whose planes meet the interior of $\Delta$. Then $|D(\Delta)|\le12$, and $\Delta\in\mathcal T(R)$ implies $D(\Delta)\subset R$.

As in the sampling framework of Clarkson and Shor~\cite[Section~2]{CS89}, we distinguish the points
that define a simplex from those whose planes meet its interior. We need the following property of
the defining points.

\begin{lemma}\label{lem:deletion}
If $\Delta\in\mathcal T(R)$ and $D(\Delta)\subset R'\subset R$, where $R'$ contains the permanent points, then $\Delta\in\mathcal T(R')$.
\end{lemma}

\begin{proof}
Let $\Delta$ arise from $G_0$, $G_1$, $G_2$. When we delete the planes of $R\setminus R'$, the cell $G_0$ grows to a cell $G_0'$. All planes through the vertices of $\Delta$ remain, so the two cells coincide near these vertices. By convexity, $v_0$ is also the lowest vertex of $G_0'$. The plane of $G_1$ contains $v_2$ and remains. It gives a facet $G_1'$ of $G_0'$ that coincides with $G_1$ near $v_1$, and $v_1$ is its lowest vertex. In the same way, $G_2$ is contained in an edge of $G_1'$, and it is equal to this edge because $v_2$ and $v_3$ are still vertices. The conditions $v_0\notin G_1'$ and $v_1\notin G_2$ are not affected.
\end{proof}

\subsection{The simplex of a fixed target}

Fix the set $B$ of four permanent points and a target $z$. Include each point outside $B$ in $R$
independently with probability $p=1/w$. To deal with targets on faces of simplices, choose a single
point $x$ of the normalized parameter space sufficiently close to $z$, \emph{before} sampling. There
are only finitely many possible closed simplices for this $B$. We can therefore avoid all their proper faces
and all simplices not containing $z$. For every $R$ there is a unique simplex $\Delta_R$ whose interior
contains $x$, and $z\in\Delta_R$.

\begin{lemma}\label{lem:conflicts}
The expected number of points of $P$ whose planes meet the closed simplex $\Delta_R$ is at most $12w$.
\end{lemma}

\begin{proof}
First count only planes meeting the interior. None of them belongs to the sample. For $a\notin B$
compare the two samples obtained by omitting or including $a$, with all other choices the same. If
$a$ is omitted, we count it when its plane meets the interior of the chosen simplex. If $a$ is
included, the same test can be made by deleting it. The two choices have probabilities $1-p$ and
$p$, respectively. Summing over $a$ gives
\[
  p\,\E k(\Delta_R)=(1-p)\,\E\#\{a\in R\setminus B:
     \text{the plane of }a\text{ meets }\inter\Delta_{R\setminus\{a\}}\}.
\]
Only points of $D(\Delta_R)$ can count on the right. Indeed, otherwise \cref{lem:deletion} preserves
$\Delta_R$, and since we use the same $x$, it is still the chosen simplex. Its interior misses the
plane of $a$. Hence $\E k(\Delta_R)\le12(1-p)/p$.

A plane meeting the simplex but not its interior contains a vertex. Adding at most $12$ points
gives $12/p=12w$.
\end{proof}

\begin{proof}[Proof of \cref{prop:local-sampling}]
For each target make the choice above. Count it if its simplex meets the planes of at most $36w$
points. By \cref{lem:conflicts} and Markov's inequality, each target is counted with probability at
least $1/2$, even conditional on $B$.

Fix a realization and consider a simplex $\Delta$ to which a counted target is assigned. Keep just
the $K\le36w$ points whose planes meet $\Delta$. This keeps the three defining points of every
target assigned to $\Delta$. All other forms have fixed nonzero signs on $\Delta$, so the ranks of
these targets decrease by the same number. Thus they still lie in one band of $b$ ranks.

For each choice of the negative side, below or above, there are at most $f(K,b)$ such targets, by
reversing the vertical direction for the second choice. Also $f(K,b)\le f(36w,b)$: add points in
general position above all the original triangle planes, preserving all original below ranks. So one
simplex accounts for at most $2f(36w,b)$ targets.

The rank of its vertex $v_2$ on the full set $P$ differs from that of an assigned target by at most
$K$, again by the fixed signs. Thus $q(v_2)\in I^{+36w}$. By \cref{eq:charge-vertices}, at most $48$
simplices are charged to the same oriented triangle, and only if its three points belong to $R$.
Averaging also over $B$, this inclusion has probability at most
\[
  \sum_{i=0}^3\binom3i\Bigl(\frac4n\Bigr)^i p^{3-i}
  =\Bigl(\frac4n+\frac1w\Bigr)^3\sm w^{-3},
\]
since any specified $i$ points are all permanent with probability at most $(4/n)^i$. Comparing the
two bounds on the expected count gives
\[
  \tfrac12 t^\pm(I)\sm f(36w,b)\,w^{-3}\,t^\pm(I^{+36w}).\qedhere
\]
\end{proof}

\subsection{Low ranks and \texorpdfstring{$k$}{k}-sets}

We stop enlarging the band when its width is comparable to its depth. At that scale we can afford
to count all triangles up to the largest rank in the band.

\begin{lemma}\label{lem:shallow}
For $D\ge1$, the number of oriented triangles of rank at most $3D/2$ is $O(nD^2)$.
\end{lemma}

\begin{proof}
Choose each point independently with probability $\eta=1/(4D)$. For an oriented triangle of rank
$q\le3D/2$ the probability of choosing its three points and none on its negative side is
\[
  \eta^3(1-\eta)^q\ge\eta^3(1-q\eta)\ge\tfrac58\eta^3 .
\]
Such a triangle is a facet of the convex hull of the sample. A hull on $l$ sampled points has at
most $2l$ such facets, counting both orientations for $l=3$ and none for $l<3$. The expected number
is at most $2\eta n$, giving the bound.
\end{proof}

\begin{proof}[Proof of \cref{thm:bands}]
We may assume $n\ge3$. Fix $L$ from \cref{prop:expansion} and choose $0<\eps<1/2$ with $L^\eps\le2$.
Put $I=\{j,\dots,j+b-1\}$ and $D=j+b$. Let $a$ be the largest nonnegative integer with $L^a b\le D$.
Each enlargement is allowed since its new width is at most $D\le n$. Hence
\[
  t_P(j,b)\le t^\pm(I)\le (2\sqrt L)^{-a}t^\pm(L^a I)
  \le (L^{-a})^{1/2+\eps}t^\pm(L^a I).
\]
The last band extends at most $D/2$ ranks beyond either end of $I$. Its largest rank is at most
$3D/2$, and $L^{-a}<Lb/D$ by maximality, also when $a=0$. By \cref{lem:shallow},
\[
  t_P(j,b)\le t^\pm(I)\sm (b/D)^{1/2+\eps}\,nD^2=n(j+b)^{3/2-\eps}b^{1/2+\eps}.\qedhere
\]
\end{proof}

\begin{proof}[Proof of \cref{thm:ksets}]
Fix a strictly separating plane for each $k$-set. A sufficiently small perturbation of $P$ keeps all these planes separating, and it can be chosen such that the points are in general position. We may also assume $n\ge4$.

Orient the separating plane of a $k$-set such that the $k$-set is on the negative side. In the notation above, with the sample $R=P$, the plane is an interior point of a cell, and exactly the $k$ forms of the $k$-set are negative in this cell. The cell has a vertex $\tau$. The signs of the forms in the cell and at $\tau$
differ only for the three vertices of $\tau$, whose forms vanish at $\tau$. Hence
\[
  \max(0,k-3)\le q(\tau)\le k .
\]
Different $k$-sets belong to different cells, and $\tau$ is a vertex of at most eight cells. So the number of $k$-sets is at most $8\,t^\pm(I)$ for the band $I$ of the ranks between $\max(0,k-3)$ and $k$. It has at most four elements, and the bound for $t^\pm(I)$ that we have just proved gives $O(nk^{3/2-\eps})$. We
choose $C$ large enough for this bound and for \cref{thm:bands}.
\end{proof}

\PaperPrintBibliography
\section*{AI disclosure}

We developed the proof of the main theorems through discussions with
GPT~6.3 Astra (OpenAI). We worked with this model and with Claude Fable~5.2
and Claude Opus~5.6 (Anthropic) to simplify and check the proofs and to
draft and revise the manuscript. We also used earlier GPT and Claude models
to explore the problem and review the literature. The authors take full
responsibility for the contents of this paper.

\PaperEndMatter

\end{document}